\documentclass[aps,prx,twocolumn,superscriptaddress,floatfix]{revtex4-2}

\usepackage[T1]{fontenc}
\usepackage[utf8]{inputenc}
\usepackage{amsmath,amssymb,graphicx,booktabs}
\newcommand{\rr}{\raggedright\let\\\tabularnewline}
\begin{document}

\title{Resonant single-qubit gates by transverse flux modulation at the sweet spot of an asymmetric SQUID transmon}

\author{Jingjing Hu}
\email{hujingjing@suat-sz.edu.cn}
\affiliation{Faculty of Computility Microelectronics, Shenzhen University of Advanced Technology, Shenzhen, Guangdong 518107, China}
\affiliation{Guangdong Provincial Key Laboratory of Computility Microelectronics, Shenzhen, Guangdong 518107, China}
\affiliation{Pengxin Quantum Technology (Shenzhen) Co., Ltd., Shenzhen 518107, China}
\author{Dengfeng Li}
\email{lidengfeng@suat-sz.edu.cn}
\affiliation{Faculty of Computility Microelectronics, Shenzhen University of Advanced Technology, Shenzhen, Guangdong 518107, China}
\affiliation{Guangdong Provincial Key Laboratory of Computility Microelectronics, Shenzhen, Guangdong 518107, China}
\affiliation{Pengxin Quantum Technology (Shenzhen) Co., Ltd., Shenzhen 518107, China}
\author{Shuoming An}
\email{anshuoming@suat-sz.edu.cn}
\affiliation{Faculty of Computility Microelectronics, Shenzhen University of Advanced Technology, Shenzhen, Guangdong 518107, China}
\affiliation{Guangdong Provincial Key Laboratory of Computility Microelectronics, Shenzhen, Guangdong 518107, China}
\affiliation{Pengxin Quantum Technology (Shenzhen) Co., Ltd., Shenzhen 518107, China}

\date{\today}

\begin{abstract}
It is commonly taken for granted that only capacitive coupling can drive transverse transitions of a transmon qubit, while its flux line merely shifts the frequency. For a symmetric SQUID, the superconducting loop of two Josephson junctions that makes the qubit tunable, charge parity forbids flux modulation from driving transitions at zero offset charge. We show that inductive coupling drives them as well: once the SQUID is made deliberately asymmetric, the flux line itself drives Rabi oscillations. The asymmetry adds a transverse term that has been part of the transmon Hamiltonian since its introduction; we establish this term as a qubit drive and give its strength in closed form. The same channel supports single-qubit gates. A 15 ns pulse with a derivative-shaped second component reaches an infidelity of 0.11 parts per million in the ideal model, on par with a charge-driven gate calibrated in the same model, and 20.4 parts per million once relaxation through the drive port is included; for ideal drive ports the two gates share the same trade-off between driving speed and relaxation at equal incident power. Because the gate reuses the flux line that every flux-tunable transmon already carries, the chip needs no capacitive drive port, which opens design choices for large-scale superconducting processors. These are numerical predictions for a reference device, with flux-line scalings proposed as experimental tests.
\end{abstract}

\maketitle

\section{Introduction}\label{sec:intro}

Superconducting circuits are a leading platform for quantum information, with circuit quantum electrodynamics providing design and control rules~\cite{blais2021,krantz2019}. The transmon suppresses charge noise exponentially~\cite{koch2007,schreier2008} and is made flux tunable by splitting its Josephson junction into a loop~\cite{koch2007}; a planar variant combines fast control with frequency tunability~\cite{barends2013}, and flux modulation also gives parametric reset~\cite{zhou2021}. A flux-tunable transmon is controlled through two lines. A capacitively coupled XY line drives rotations, and an inductively coupled Z line, the flux-bias line, tunes the frequency through a superconducting quantum interference device, or SQUID, a loop of two Josephson junctions. Each line occupies an on-chip port and adds its own room-temperature electronics, attenuation, heat load~\cite{krinner2019}, and wiring down the cryostat. If the Z line could also drive rotations, the on-chip capacitive port of the XY line and its routing would be unnecessary, although the Z line would then have to carry a microwave tone.

For a symmetric SQUID it cannot, and a selection rule says why. Let $\hat\varphi$ be the qubit-island phase, the average of the two junction phases, and $\varphi_x=\pi\Phi_{\rm ext}/\Phi_0$ the reduced external flux, with $\Phi_0=h/2e$ the flux quantum. Flux enters the Hamiltonian only through an effective Josephson energy proportional to $\cos\varphi_x$, so flux modulation acts through the even operator $\cos\hat\varphi$, unchanged under $\hat\varphi\to-\hat\varphi$. At zero offset charge, where charge-parity symmetry is exact, eigenstates alternate in parity and an even operator never connects the ground state $|g\rangle$ to the first excited state $|e\rangle$: $\langle g|\cos\hat\varphi|e\rangle=0$ at every bias point. Flux modulation is then purely longitudinal and cannot rotate the qubit.

Two cases delimit the rule. At a general offset charge $n_g$, the residual charge on the island in units of Cooper pairs, the charging energy breaks the symmetry and leaves an exponentially small residual, quantified in Sec.~\ref{sec:selection}. Fluxonium qubits are the opposite case: at half flux their flux modulation is linear in the phase variable and is a transverse drive by selection rule~\cite{weiss2022}, which has been used for fast single-qubit gates~\cite{zhang2021}. A low-pass-filtered flux line with subharmonic drives has even given full control of a fluxonium through a single channel~\cite{schirk2025}.

Here we show that the flux line of a transmon drives resonant Rabi oscillations and single-qubit gates at the upper sweet spot, zero external flux, once the SQUID is made asymmetric. The asymmetry is $d=(E_{J1}-E_{J2})/E_{J\Sigma}$, the relative difference of the Josephson energies $E_{J1}$ and $E_{J2}$ of the two junctions, with sum $E_{J\Sigma}$. For $d\neq0$ the Hamiltonian contains the odd term $-dE_{J\Sigma}\sin\varphi_x\sin\hat\varphi$. Near the upper sweet spot $\sin\varphi_x\simeq\varphi_x$, so a small flux modulation multiplies $\sin\hat\varphi$, which connects $|g\rangle$ and $|e\rangle$: the modulation becomes a transverse drive. Modern asymmetric-SQUID qubits choose this asymmetry deliberately: Strand et al.~\cite{strand2013} used $d\approx0.49$, Sete et al.~\cite{sete2017} used $d=0.50$, Manenti et al.~\cite{manenti2021} imply $d\approx0.6$, and Dalton et al.~\cite{dalton2026} fit $d=0.56$ and $0.58$.

The analysis rests on exact diagonalization of the circuit Hamiltonian in the charge basis with the offset charge retained, checked against full five-level time-domain evolution. The transverse matrix element takes a closed form, the product of the depth of the potential well, the rate at which the asymmetry displaces its minimum, and the matrix element inside the displaced well. It is smallest at the sweet spot, where an estimate that holds the wave function fixed places its maximum, because moving away from the sweet spot makes the well shallower and the displacement faster at once. The Rabi rate is therefore $4.6\%$ higher at a bias of $0.1\Phi_0$ and $19.9\%$ higher at $0.2\Phi_0$. The rate formula of the two-level picture survives the full simulation to within $0.6\%$, and the symmetric device stays at numerical zero at zero offset charge. Because the same operator also couples $|e\rangle$ to the second excited state $|f\rangle$, fast gates leak. A three-level phase diagram maps the leakage against drive frequency and amplitude, and a pulse with a derivative-shaped second component suppresses it.

Earlier work established the ingredients of this channel without turning it into a qubit drive. In the paper that introduced the transmon, Koch et al.~\cite{koch2007} wrote the split-transmon Hamiltonian as a displaced cosine well, noted that the flux dependence of the well position may allow additional qubit control by ac magnetic fields, and estimated the relaxation through the flux line that the asymmetry adds. Later work put flux modulation to longitudinal use, as frequency modulation and sidebands~\cite{beaudoin2012,strand2013,didier2018}, and identified the same first-harmonic term in the Bessel expansion of a strongly driven SQUID~\cite{deve2026}; Sec.~\ref{sec:boundary} gives the lineage.

The inductive transverse channel of the upper sweet spot becomes an operating point in this work, with exact matrix elements, its bias dependence, its leakage and coherence budget, a calibrated gate, and the engineering conditions that come with it. Existing single-line experiments do not separate this channel from capacitive driving: they rotate the qubit through a shared capacitive port~\cite{manenti2021}, through an on-chip filter with mixed inductive and capacitive coupling at the lower sweet spot, half a flux quantum~\cite{dalton2026}, or through a coupler~\cite{gulacsi2026}.

Section~\ref{sec:model} derives the Hamiltonian and the selection rule, Sec.~\ref{sec:direct} establishes the Rabi rate and the coherence budget of the channel, and Sec.~\ref{sec:multilevel} treats leakage and the shaped gate. Section~\ref{sec:rules} collects design rules, a calibration protocol, and proposed experimental signatures, Sec.~\ref{sec:boundary} places the results among existing work, and Sec.~\ref{sec:limits} states the benefits, costs, and limitations. All results are numerical simulations of the circuit model.

\section{Circuit model, flux assignment, and selection rules}\label{sec:model}

An asymmetric SQUID shunted by a capacitance has two flux-dependent terms in its Hamiltonian, one even and one odd in the island phase, and only the odd one couples flux to the qubit transition at the sweet spot.

\subsection{Circuit and asymmetric-SQUID Hamiltonian}\label{sec:hamiltonian}

\begin{figure}[!tb]
\includegraphics[width=\linewidth]{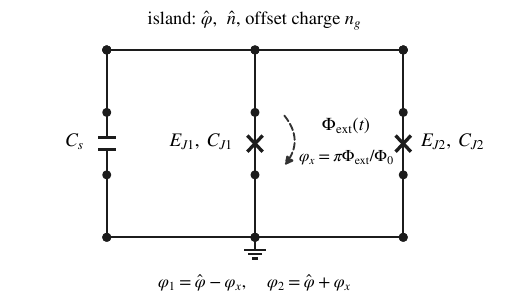}
\caption{Circuit and variable conventions for the asymmetric-SQUID transmon. The island with phase $\hat\varphi$, Cooper-pair number $\hat n$, and offset charge $n_g$ couples to ground through the shunt capacitance $C_s$ and the two Josephson junctions, labeled by energies and capacitances $(E_{J1},C_{J1})$ and $(E_{J2},C_{J2})$, that form the SQUID loop; each junction is a thin insulating barrier between superconductors. The external flux $\Phi_{\rm ext}(t)$ threads the loop and defines $\varphi_x(t)=\pi\Phi_{\rm ext}(t)/\Phi_0$, where $\Phi_0=h/2e$ is the flux quantum; the junction phases are $\varphi_1=\hat\varphi-\varphi_x$ and $\varphi_2=\hat\varphi+\varphi_x$.}
\label{fig:circuit}
\end{figure}

The device, shown in Fig.~\ref{fig:circuit}, is an asymmetric dc SQUID shunted by a capacitance $C_s$, with two Josephson junctions of energies and capacitances $(E_{J1},C_{J1})$ and $(E_{J2},C_{J2})$. We write $E_{J\Sigma}=E_{J1}+E_{J2}$, $d=(E_{J1}-E_{J2})/E_{J\Sigma}$, and $E_C=e^2/(2C_\Sigma)$ with $C_\Sigma=C_s+C_{J1}+C_{J2}$; $E_C$ is the charging energy. The junction capacitances form a small fraction of $C_\Sigma$, so we set $C_{J1}=C_{J2}=C_J$; Appendix~\ref{app:A} addresses the residual. The node phase $\hat\varphi$ is the average of the two junction phases, and the external flux is written $\varphi_x(t)=\pi\Phi_{\rm ext}(t)/\Phi_0$, where $\Phi_0=h/2e$ is the flux quantum. With the phase convention $\varphi_1=\varphi-\varphi_x$ and $\varphi_2=\varphi+\varphi_x$, the potential energy is
\begin{equation}
\begin{aligned}
U(\hat\varphi,\varphi_x)
&=-E_{J1}\cos(\hat\varphi-\varphi_x)-E_{J2}\cos(\hat\varphi+\varphi_x)\\
&=-E_{J\Sigma}\cos\varphi_x\cos\hat\varphi-dE_{J\Sigma}\sin\varphi_x\sin\hat\varphi .
\end{aligned}
\label{eq:U}
\end{equation}

The charging term gives $4E_C\hat n^2$, and the gate charge enters as the offset charge $n_g$ through $\hat n\to\hat n-n_g$. The time-dependent Hamiltonian is therefore
\begin{equation}
\begin{aligned}
H(t)&=4E_C(\hat n-n_g)^2-E_{J\Sigma}\cos\varphi_x(t)\cos\hat\varphi\\
&\quad-dE_{J\Sigma}\sin\varphi_x(t)\sin\hat\varphi .
\end{aligned}
\label{eq:H}
\end{equation}

Here $\hat n$ is the Cooper-pair number operator with $[\hat\varphi,\hat n]=i$; in the charge basis $\hat n$ is diagonal, and $\cos\hat\varphi$ and $\sin\hat\varphi$ connect only neighboring charge states through $\langle n+1|\cos\hat\varphi|n\rangle=\tfrac12$ and $\langle n+1|\sin\hat\varphi|n\rangle=\frac{1}{2i}$. Equation~\eqref{eq:H} is the starting point of the paper; standard formulations of cavity quantum electrodynamics and circuit quantization are given in Refs.~\cite{blais2021,you2019,vool2017}. Numerical diagonalization uses charge states $n=-N,\ldots,N$ with half-width $N=25$; the levels and matrix elements agree to machine precision for $N=15$, $25$, $40$, and $60$.

The baseline is a reference device with $E_{J\Sigma}/h=15.8\,\mathrm{GHz}$, $C_\Sigma=90.0\,\mathrm{fF}$, and $d=0.50$, which corresponds to $E_C/h=0.21522\,\mathrm{GHz}$. The asymmetry is the junction-area design choice of the devices quoted in Sec.~\ref{sec:intro}, and we use $d=10\%$ and $d=30\%$ as contrast settings.

At the upper sweet spot $\varphi_x^0=0$ with $n_g=0$, exact diagonalization of Eq.~\eqref{eq:H} gives the spectrum of the reference device. We label the ground, first-excited, and second-excited states $|g\rangle$, $|e\rangle$, and $|f\rangle$, with subscripts 0, 1, and 2 in transition and matrix-element labels referring to these states in order. The cyclic transition frequency is $f_{01}=4.990540\,\mathrm{GHz}$, counted in cycles per second, and the cyclic anharmonicity is $\tilde\alpha=\alpha/2\pi=f_{12}-f_{01}=-240.11\,\mathrm{MHz}$, with $\alpha=\omega_{12}-\omega_{01}$ its angular counterpart. The transverse matrix elements are $m_{01}=|\langle g|\sin\hat\varphi|e\rangle|=0.380184$ and $m_{12}=|\langle e|\sin\hat\varphi|f\rangle|=0.499186$, with ratio $r=m_{12}/m_{01}=1.31301$. The leading harmonic estimate of the anharmonicity is $-E_C/h=-215.22\,\mathrm{MHz}$; the exact value is $11.6\%$ larger in magnitude than the leading estimate. The harmonic-oscillator zero-point phase width is $\varphi_{\rm zpf}=(2E_C/E_{J\Sigma})^{1/4}=0.40627$, and the exact $m_{01}$ is $6.42\%$ lower. That shortfall makes the leading-order Rabi rate $6.9\%$ too high.

Two consistent assignments of the time-dependent flux to the two junctions, the symmetric assignment of Eqs.~\eqref{eq:U} and~\eqref{eq:H} and a single-sided assignment, are related by the unitary transformation of Eq.~\eqref{eq:gauge}; Appendix~\ref{app:A} derives both assignments, the induced coupling $-\hbar\dot\varphi_x\hat n$ between the flux rate and the island charge that the single-sided assignment requires, and the numerical check that fixes its sign and coefficient.

\subsection{Selection rules}\label{sec:selection}

For a small flux swing $\delta\varphi_x$, expansion of Eq.~\eqref{eq:H} yields
\begin{equation}
\begin{aligned}
\delta H(t)&=\frac{\partial H}{\partial\varphi_x}\bigg|_{\varphi_x^0}\delta\varphi_x(t)\\
&=\Big[\underbrace{E_{J\Sigma}\sin\varphi_x^0\cos\hat\varphi}_{\text{even, longitudinal}}\\
&\qquad-\underbrace{dE_{J\Sigma}\cos\varphi_x^0\sin\hat\varphi}_{\text{odd, transverse}}\Big]\delta\varphi_x(t).
\end{aligned}
\label{eq:dH}
\end{equation}
The even operator $\cos\hat\varphi$ produces diagonal longitudinal frequency modulation with coefficient proportional to $\sin\varphi_x^0$; the odd operator $\sin\hat\varphi$ connects adjacent levels with coefficient proportional to $d\cos\varphi_x^0$.

For $d=0$, the potential $-E_{J\Sigma}\cos\varphi_x\cos\hat\varphi$ is even under $\hat\varphi\to-\hat\varphi$, and the eigenstates alternate in parity with level number: $|g\rangle$ is even and $|e\rangle$ is odd. At zero offset charge, where the charging term preserves this symmetry, $\langle g|\cos\hat\varphi|e\rangle=0$ holds at every bias point. The parity is exact at the charge-symmetry points $n_g=0$ and $n_g=0.5$ modulo one. At a general offset charge the charging term $4E_C(\hat n-n_g)^2$ breaks it and leaves a residual that is exponentially small in $E_J/E_C$ but nonzero.

\begin{figure*}[!t]
\includegraphics[width=\textwidth]{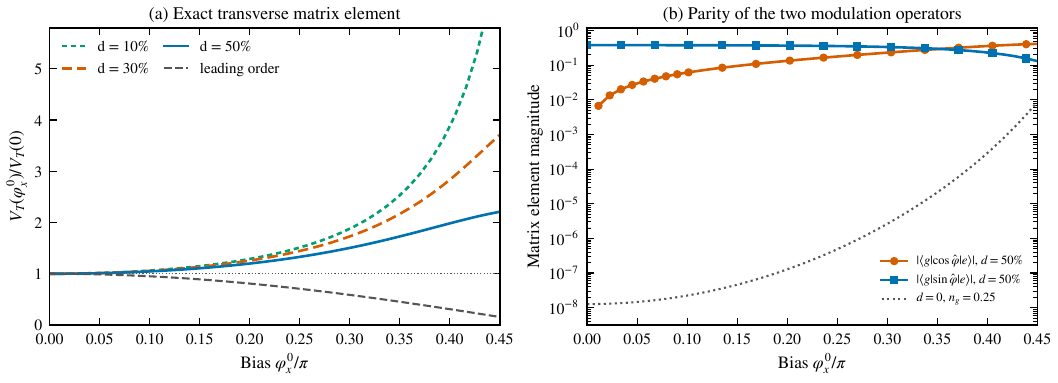}
\caption{Parity selection rule and exact transverse flux matrix element. (a) Normalized exact matrix element $V_T(\varphi_x^0)/V_T(0)$ against bias $\varphi_x^0/\pi$ for $d=10\%$, $30\%$, and $50\%$, with the dashed gray leading-order envelope of Eq.~\eqref{eq:VTlead} normalized to 1 at the sweet spot. The envelope decreases monotonically with bias, whereas the exact curves leave the sweet spot with a horizontal tangent and rise with bias above the envelope. (b) Magnitude of the even-operator matrix element $|\langle g|\cos\hat\varphi|e\rangle|$ and the odd-operator matrix element $|\langle g|\sin\hat\varphi|e\rangle|$ against bias for $d=50\%$; the dotted gray curve is the residual even matrix element for $d=0$ at $n_g=0.25$.}
\label{fig:selection}
\end{figure*}

For $d=0$, $n_g=0.25$, and $\varphi_x^0=0.1\pi$, exact diagonalization gives $|\langle g|\cos\hat\varphi|e\rangle|=2.24\times10^{-8}$; the residual grows with bias and reaches $8.8\times10^{-3}$ at $0.45\pi$, as shown in Fig.~\ref{fig:selection}(b). At $n_g=0$ and $0.5$, across 41 bias points in $0\le\varphi_x^0\le0.45\pi$, the maximum of $|\langle g|\cos\hat\varphi|e\rangle|$ stays below $6.4\times10^{-16}$ and the maximum of the transverse matrix element is $9.7\times10^{-15}\,\mathrm{GHz}$, both at numerical zero. A flux-modulated drive whose frequency $f_d$ equals $f_{01}$ therefore cannot drive $|g\rangle\leftrightarrow|e\rangle$ transitions and leaves only longitudinal modulation. The only transition it can drive is the same-parity $|g\rangle\to|f\rangle$, reached by a single-photon line at $f_{02}$, the $|g\rangle\to|f\rangle$ frequency, or by a two-photon line at $f_{02}/2$. Both lines are treated in Sec.~\ref{sec:multilevel}. The single-photon $|e\rangle\to|f\rangle$ line at $f_{12}=f_{01}+\tilde\alpha=4.750\,\mathrm{GHz}$ appears in Fig.~\ref{fig:phase}(a) only as a faint maximum, because $|e\rangle$ is populated off-resonantly at that drive frequency.

For $d\neq0$, the odd-parity $\sin\hat\varphi$ term connects $|g\rangle$ and $|e\rangle$. We express the exact transverse matrix element in frequency units,
\begin{equation}
V_T(\varphi_x^0)=\frac{1}{h}\Bigl|\bigl\langle g(\varphi_x^0)\bigr|\,\frac{\partial H}{\partial\varphi_x}\bigr|_{\varphi_x^0}\,\bigl|e(\varphi_x^0)\bigr\rangle\Bigr| ,
\label{eq:VT}
\end{equation}
where $h$ is Planck's constant and $V_T$ is quoted in GHz. At $\varphi_x^0=0$, only the second term of Eq.~\eqref{eq:dH} survives and $V_T(0)=d(E_{J\Sigma}/h)m_{01}$, which is $3.003455\,\mathrm{GHz}$ for the baseline $d=0.50$. The leading-order approximation keeps only this term at finite bias with $m_{01}(0)$ fixed at the sweet spot,
\begin{equation}
V_T^{\rm lead}(\varphi_x^0)=d\,\frac{E_{J\Sigma}}{h}\cos\varphi_x^0\,m_{01}(0),
\label{eq:VTlead}
\end{equation}
which decreases monotonically and is maximal at the sweet spot.

The exact matrix element has a closed form, and it predicts the opposite curvature. In the split transmon the asymmetry moves the minimum of the potential well to $\theta_{\rm w}$, with $\tan\theta_{\rm w}=d\tan\varphi_x^0$, and sets the well depth to $E_{J\Sigma}R$, where $R=(\cos^2\varphi_x^0+d^2\sin^2\varphi_x^0)^{1/2}$ falls from 1 at the upper sweet spot to $d$ at the lower one~\cite{koch2007,blais2021}. Shifting the phase origin to $\theta_{\rm w}$ leaves the charging term unchanged and maps the static Hamiltonian onto that of a well of depth $E_{J\Sigma}R$; at zero offset charge the $\cos\hat\varphi$ part of Eq.~\eqref{eq:dH} then has no matrix element between the lowest two states, which have opposite parity. Appendix~\ref{app:A} gives the steps, and the result is
\begin{equation}
V_T(\varphi_x^0)=d\,\frac{E_{J\Sigma}}{h}\,\frac{m_{01}(R)}{R},
\label{eq:VTwell}
\end{equation}
where $m_{01}(R)$ is the matrix element of $\sin\hat\varphi$ between the lowest two states of a well of depth $E_{J\Sigma}R$, so $m_{01}(1)=m_{01}$.

Equation~\eqref{eq:VTwell} agrees with direct diagonalization of Eq.~\eqref{eq:VT} to within $2\times10^{-15}$ over $0\le\varphi_x^0\le0.45\pi$ for $d=10\%$, $30\%$, and $50\%$. Its right side is the well depth $E_{J\Sigma}R$ times the displacement rate $|\theta_{\rm w}'|=d/R^2$ of the minimum times $m_{01}(R)$, and the bias dependence enters through two factors. Moving away from the upper sweet spot lowers $R$, and $m_{01}(R)$ grows as the well becomes shallower; for the reference charging and Josephson energies it decreases monotonically with $R$ over $0.05\le R\le1$, which covers every asymmetry down to $d=10\%$. Hence $V_T(\varphi_x^0)\ge V_T(0)/R>V_T(0)$ between the two sweet spots at these asymmetries: away from the upper sweet spot the well is shallower and its minimum moves faster at once, which makes the upper sweet spot the minimum of the transverse coupling. The leading-order formula of Eq.~\eqref{eq:VTlead} replaces $1/R$ by the smaller factor $\cos\varphi_x^0$ and holds $m_{01}$ fixed, which is why it places the maximum at the sweet spot.

Direct diagonalization gives the same curvature: the normalized matrix element has a local minimum at $\varphi_x^0=0$ and rises at small bias as
\begin{equation}
\frac{V_T(\varphi_x^0)}{V_T(0)}=1+c_2\,(\varphi_x^0)^2+\cdots,
\end{equation}
with $c_2=0.46$ for $d=50\%$, $0.55$ for $d=30\%$, and $0.60$ for $d=10\%$, evaluated at the first nonzero bias grid point $\varphi_x^0=0.035$. The quadratic form describes the local minimum for $|\varphi_x^0|\lesssim0.2\pi$, beyond which the quartic term becomes visible, and the rise slows at large bias, as shown in Fig.~\ref{fig:selection}(a).

For example, at $d=50\%$ and $\varphi_x^0=0.1\pi$ the well factor is $R=0.9635$: the geometric factor $1/R=1.0379$ and the matrix-element ratio $m_{01}(R)/m_{01}(1)=1.008$ combine into the $4.6\%$ enhancement, which lies $10.0\%$ above the leading-order envelope of Eq.~\eqref{eq:VTlead}. At $0.2\pi$ the enhancement reaches $19.9\%$. Figure~\ref{fig:selection}(b) shows the same effect in the original phase variable: the asymmetry lets the even operator $\cos\hat\varphi$ acquire an odd matrix element, so that $|\langle g|\cos\hat\varphi|e\rangle|$ grows from zero with bias and reaches $0.415$ at $0.45\pi$, while $|\langle g|\sin\hat\varphi|e\rangle|$ decreases from $0.380$ at the sweet spot to $0.131$.

Equation~\eqref{eq:VTwell} also covers the lower sweet spot $\varphi_x^0=\pi/2$. There the well is shallowest, with depth $dE_{J\Sigma}$, and its minimum moves fastest, at rate $1/d$, so $V_T=(E_{J\Sigma}/h)\,m_{01}(d)$; in the original phase variable the drive operator is $\partial H/\partial\varphi_x=E_{J\Sigma}\cos\hat\varphi$, and $m_{01}(d)$ is the $\cos\hat\varphi$ matrix element $m_{01}^{\cos}$ of Table~\ref{tab:dualsweet}.

At the lower sweet spot the baseline $d=0.50$ gives a deep transmon: the exact charge basis yields $f_{01}=3457.90\,\mathrm{MHz}$, $\tilde\alpha=-256.3\,\mathrm{MHz}$, $E_J^{\rm eff}/E_C=36.7$ with $E_J^{\rm eff}=dE_{J\Sigma}$, and $V_T=6.928\,\mathrm{GHz}$; changing $n_g$ from 0 to 0.5 shifts $f_{01}$ by only $-0.098\,\mathrm{MHz}$, $\tilde\alpha$ from $-256.3$ to $-253.6\,\mathrm{MHz}$, and $V_T$ by $-0.19\,\mathrm{MHz}$. The charge insensitivity requires a large $d$: at $d=10\%$ the effective $E_J/E_C$ is about $7$ and the lower sweet spot becomes charge-sensitive. The two sweet spots are complementary: at the upper one the transverse operator is purely the $d$-induced $\sin\hat\varphi$ term, and at the lower one it is purely the $\cos\hat\varphi$ well-displacement term. Table~\ref{tab:dualsweet} collects the comparison and Appendix~\ref{app:D} gives the full set of numbers.

\begin{table}[!htbp]
\caption{Upper and lower flux sweet spots for the baseline device with $d=0.50$ and $n_g=0$. Both are first-order flux-insensitive; at the upper sweet spot the transverse operator is the $d$-induced $\sin\hat\varphi$ term, and at the lower sweet spot it is the $\cos\hat\varphi$ well-displacement term. The reference port has resistance $R_0=50\,\Omega$, mutual inductance $M=5\,\mathrm{pH}$ between line and SQUID, and chip power $P_{\rm chip}=-72.9\,\mathrm{dBm}$; $V_T$ is the transverse flux matrix element of Eq.~\eqref{eq:VT}, $f_R^Z$ the cyclic Rabi frequency, quoted in cycles per second, $T_1^Z$ the spontaneous-emission lifetime through the Z-line port, $E_J^{\rm eff}$ the effective Josephson energy, and $m_{01}^{\sin}$ and $m_{01}^{\cos}$ the transverse matrix elements at the upper and lower spots.}
\label{tab:dualsweet}
\begin{tabular}{@{}lrr@{}}
\toprule
Quantity & Upper $\varphi_x^0=0$ & Lower $\varphi_x^0=\pi/2$ \\
\midrule
$f_{01}$ (GHz) & 4.9905 & 3.4579 \\
$\tilde\alpha$ (MHz) & $-240.1$ & $-256.3$ \\
$E_J^{\rm eff}/E_C$ & 73.4 & 36.7 \\
Dominant matrix element & $m_{01}^{\sin}=0.3802$ & $m_{01}^{\cos}=0.4385$ \\
$V_T$ (GHz) & 3.0035 & 6.9277 \\
$f_R^Z$ at reference port (MHz) & 65.36 & 150.7 \\
$T_1^Z$ at reference port (ms) & 0.368 & 0.0998 \\
$f_{01}$ shift, $n_g:0\to0.5$ & $-0.206$ kHz & $-0.098$ MHz \\
\bottomrule
\end{tabular}
\end{table}

\section{Flux-modulated Rabi dynamics and coherence budget}\label{sec:direct}

The transverse matrix element fixes the Rabi rate, and the flux port that drives the qubit also limits its coherence.

\subsection{Two-level Rabi formula and exact matrix-element correction}\label{sec:rabiformula}

Let the external flux be modulated near the upper sweet spot as $\varphi_x(t)=\varphi_x^0+\delta\varphi_x\cos(2\pi f_d t)$, with $f_d$ the drive frequency and $\delta\varphi_x=\pi\delta\Phi/\Phi_0\ll1$, where $\delta\Phi$ is the flux swing and $\varphi_x^0$ the static bias. We denote by $\Delta\Phi$ the static flux offset from the sweet spot, so that $\varphi_x^0=\pi\Delta\Phi/\Phi_0$. In the rotating-wave approximation at $f_d=f_{01}$, the cyclic Rabi frequency set by Eq.~\eqref{eq:dH} is
\begin{equation}
f_R^Z(\varphi_x^0)=V_T(\varphi_x^0)\,\delta\varphi_x ,
\label{eq:OmegaR}
\end{equation}
and the angular Rabi frequency is $\Omega_R^Z=2\pi f_R^Z$.

At the sweet spot $V_T(0)=d(E_{J\Sigma}/h)m_{01}$. If the harmonic-oscillator value $m_{01}\approx\varphi_{\rm zpf}$ is used in addition, Eq.~\eqref{eq:OmegaR} reduces to the leading-order estimate
\begin{equation}
f_R^{Z,\rm lead}=\frac{dE_{J\Sigma}}{h}\,\delta\varphi_x\,\varphi_{\rm zpf},\qquad
\varphi_{\rm zpf}=\left(\frac{2E_C}{E_{J\Sigma}}\right)^{1/4}.
\label{eq:OmegaRlead}
\end{equation}
For the reference device with $d=0.50$ and a flux swing $\delta\Phi/\Phi_0=1\%$, we have $\delta\varphi_x=0.031416$; Eq.~\eqref{eq:OmegaR} gives $f_R^Z=94.36\,\mathrm{MHz}$, whereas Eq.~\eqref{eq:OmegaRlead} gives $100.8\,\mathrm{MHz}$. The $6.9\%$ overestimate arises because $m_{01}/\varphi_{\rm zpf}=0.9358$: the leading-order formula replaces $\sin\hat\varphi$ by $\hat\varphi$; retaining the exact matrix element costs one diagonalization.

Three shortcuts misstate this rate. First, the longitudinal slope $\partial f_{01}/\partial\Phi$ vanishes at the sweet spot while the transverse channel is open, so a longitudinal-slope formula cannot estimate the drive. Second, a single-sided flux assignment that omits the induced $-\hbar\dot\varphi_x\hat n$ term yields gauge-dependent matrix elements; Appendix~\ref{app:A} shows that the unitary mapping is mandatory. Third, the cyclic Rabi frequency $f_R^Z$ in Eq.~\eqref{eq:OmegaR} is fixed by the rotating-frame Hamiltonian $H_{\rm rot}/h=(f_R^Z/2)\sigma_x$, for which $P_e(t)=\sin^2(\pi f_R^Zt)$. Quoting half the population-oscillation frequency, or dropping the $1/2$ from the Hamiltonian, changes the answer by a factor of two. All rates below use Eq.~\eqref{eq:OmegaR}, and the full five-level time-domain fit in Sec.~\ref{sec:rabisim} checks it independently. Equation~\eqref{eq:OmegaR} also carries the full bias dependence of the rate through $V_T(\varphi_x^0)$ of Eq.~\eqref{eq:VT}.

\subsection{Direct modulation: full five-level verification}\label{sec:rabisim}

Equation~\eqref{eq:OmegaR} relies on the rotating-wave approximation and on a small flux swing. To test both, we evolve the full time-dependent Hamiltonian of Eq.~\eqref{eq:H} in the five-level eigenbasis of the static bias $\varphi_x^0$ without the rotating-wave approximation and without linearizing $\cos\varphi_x(t)$ or $\sin\varphi_x(t)$.

Let $C_{\mu\nu}$ and $S_{\mu\nu}$ be the matrices of $\cos\hat\varphi$ and $\sin\hat\varphi$ in this five-level eigenbasis, let $\varepsilon_\nu$ be the static eigenenergies with frequencies $E_\nu=\varepsilon_\nu/h$, and let $\mathcal H(t)=H(t)/h$ and $\mathcal E_J=E_{J\Sigma}/h$ be the Hamiltonian and Josephson energy in frequency units. The resulting Hamiltonian, called the lab-frame model below, retains the full longitudinal $\cos\varphi_x(t)$ term and all higher harmonics:
\begin{equation}
\begin{aligned}
\mathcal H(t)&=\sum_\nu E_\nu|\nu\rangle\langle\nu|
+\mathcal E_J\big[\cos\varphi_x^0-\cos\varphi_x(t)\big]C\\
&\quad-d\mathcal E_J\big[\sin\varphi_x(t)-\sin\varphi_x^0\big]S .
\end{aligned}
\label{eq:H5}
\end{equation}
Numerical propagation uses the midpoint exponential scheme with time step $\Delta t=6.25\times10^{-4}\,\mathrm{ns}$ over an evolution window of at least $4.2$ Rabi periods; the frequency is extracted by a least-squares fit of the excited-state population $P_e(t)$ to $a+b\cos(2\pi f t)+c\sin(2\pi f t)$. The parameters are $d=0.50$, $n_g=0$, $f_d=f_{01}$, and $\varphi_x^0=0$.

\begin{figure*}[!t]
\includegraphics[width=\textwidth]{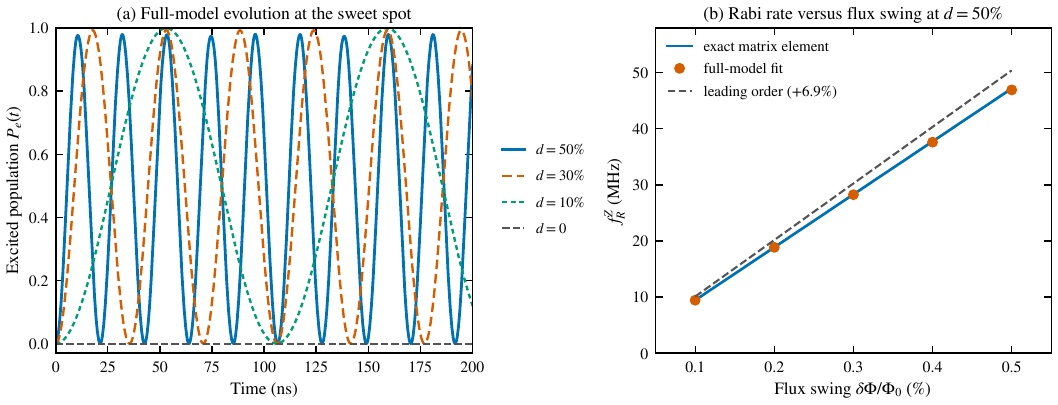}
\caption{Direct-modulation Rabi dynamics in the full five-level model. (a) Excited-state population $P_e(t)$ at the sweet spot under sinusoidal modulation with $\delta\Phi/\Phi_0=0.5\%$ for $d=50\%$, $30\%$, $10\%$, and the $d=0$ control at $n_g=0$. Larger asymmetry gives a faster Rabi oscillation; the $d=0$ curve stays at the numerical floor. (b) Fitted cyclic Rabi frequency $f_R^Z$ against flux swing $\delta\Phi/\Phi_0$ at the baseline $d=50\%$. Circles are full-model fits, the solid line is Eq.~\eqref{eq:OmegaR} with the exact matrix element, and the dashed line is the harmonic leading-order Eq.~\eqref{eq:OmegaRlead}.}
\label{fig:rabi}
\end{figure*}

The five-level evolution follows Eq.~\eqref{eq:OmegaR} to within $0.6\%$ across the gate-scale swings. For the baseline $d=50\%$ and $\delta\Phi/\Phi_0=0.5\%$, $P_e(t)$ is a clean $\sin^2$ oscillation that reaches unity within a single Rabi period, as shown in Fig.~\ref{fig:rabi}(a); the curves for $d=10\%$ and $d=30\%$ at the same swing oscillate more slowly. At the same swing the $d=0$ curve at $n_g=0$ reaches at most $P_e=1.7\times10^{-39}$, confirming the selection rule. At the five gate-scale swing points shown in Fig.~\ref{fig:rabi}(b), the fitted frequency deviates from Eq.~\eqref{eq:OmegaR} by $-0.023\%$ to $-0.517\%$. The relative deviation scales quadratically with the swing and arises mainly from the off-resonant coupling to $|f\rangle$ already present in the three-level rotating-wave model, with a smaller contribution from the finite-swing longitudinal $\cos\varphi_x$ term in Eq.~\eqref{eq:H5}. Halving the time step from $1.25\times10^{-3}$ to $6.25\times10^{-4}\,\mathrm{ns}$ changes the $0.5\%$ deviation from $-0.522\%$ to $-0.517\%$, which confirms second-order convergence of the midpoint scheme. Changing the level cutoff from 4 to 5 or 6 changes the fitted frequency by $1.9\times10^{-7}\,\mathrm{GHz}$, so five levels are converged.

A bias control at $\varphi_x^0=0$, $0.1\pi$, and $0.2\pi$ with $\delta\Phi/\Phi_0=0.5\%$ gives fitted frequencies $0.046932$, $0.049076$, and $0.056182\,\mathrm{GHz}$, against Eq.~\eqref{eq:OmegaR} values $0.047178$, $0.049355$, and $0.056587\,\mathrm{GHz}$, with deviations of $-0.522\%$, $-0.566\%$, and $-0.716\%$. The monotonic rise confirms the exact-matrix-element enhancement of Sec.~\ref{sec:selection} rather than the decrease of the leading-order cosine envelope.

Extending the check to $\varphi_x^0=0.3\pi$ and $0.45\pi$ for the three asymmetries keeps the fitted rate within $2\%$ of Eq.~\eqref{eq:OmegaR}, although $f_{01}$ falls to $2.0089\,\mathrm{GHz}$ at $d=10\%$ and the rotating-wave parameter $r f_R/(2|\tilde\alpha|)$, with $r$ the matrix-element ratio of Sec.~\ref{sec:hamiltonian}, grows to $0.27$ for $d=50\%$; Appendix~\ref{app:D} lists the deviations of the fitted rate from Eq.~\eqref{eq:OmegaR}. These large biases verify the rate formula, while gate optimization stays at the sweet spot, where first-order flux-noise sensitivity vanishes. At the reference-port swing of Sec.~\ref{sec:rate} the full model lies $0.985\%$ below Eq.~\eqref{eq:OmegaR}; the single-tone budgets below quote Eq.~\eqref{eq:OmegaR} throughout.

\subsection{Offset charge and charge dispersion}\label{sec:ng}

Retaining $n_g$ in Eq.~\eqref{eq:H} makes charge insensitivity an explicit result. With all other parameters fixed, scanning $n_g\in[0,0.5]$ in steps of $0.125$ gives shifts from $n_g=0$ to $0.5$ of $-0.206\,\mathrm{kHz}$ in $f_{01}$, $+0.0086\,\mathrm{MHz}$ in $\tilde\alpha$, and $-1.52\times10^{-8}$ in $m_{01}$. The shifts are real but exponentially small, as expected for charge dispersion at large $E_J/E_C$: $f_{01}$ moves by a relative $4\times10^{-8}$, the anharmonicity by a relative $3.6\times10^{-5}$, and $m_{01}$ by $4\times10^{-8}$. Time-domain direct modulation confirms the same conclusion: at $\delta\Phi/\Phi_0=0.5\%$, the maximum population difference relative to $n_g=0$ is $2.4\times10^{-5}$ for $n_g=0.25$ and $4.8\times10^{-5}$ for $n_g=0.5$, and the fitted Rabi frequency shifts by only $-8.4\,\mathrm{Hz}$ and $-16.8\,\mathrm{Hz}$, a relative shift of $3.6\times10^{-7}$.

\subsection{Exact rate along bias}\label{sec:rate}

We evaluate the drive rate at fixed power using a short-circuited $50\,\Omega$ port. With $P_{\rm chip}$ the incident power at the chip reference plane and $R_0=50\,\Omega$, the current amplitude is $I_0=2I^+=\sqrt{8P_{\rm chip}/R_0}$, where $I^+$ is the forward current amplitude; the flux swing is $\delta\Phi=MI_0$ and $\delta\varphi_x=\pi MI_0/\Phi_0$, where $M$ is the mutual inductance between the line and the SQUID. The reference point $P_{\rm chip}=-72.9\,\mathrm{dBm}$, $M=5\,\mathrm{pH}$, and $R_0=50\,\Omega$ gives $I_0=2.865\,\mu\mathrm{A}$, $\delta\Phi/\Phi_0=6.927\times10^{-3}$, $\delta\varphi_x=0.021760$, and $f_R^Z(0)=65.36\,\mathrm{MHz}$.

Figure~\ref{fig:tradeoff}(a) compares, in solid and dotted curves, the exact rate from Eq.~\eqref{eq:OmegaR} with the leading-order cosine envelope along the bias axis that runs from the upper to the lower sweet spot. The two agree at small offset and separate as the bias offset grows. At $\Delta\Phi/\Phi_0=0.1$ the exact rate for $d=50\%$ is already $4.6\%$ above its sweet-spot value, while the leading-order envelope is $4.9\%$ below; at $\Delta\Phi/\Phi_0=0.2$ the exact rate is $19.9\%$ above and the leading-order envelope is $19.1\%$ below. Even at $d=30\%$ the sweet-spot rate, $39.2\,\mathrm{MHz}$, exceeds the $37.1\,\mathrm{MHz}$ of the capacitive reference port defined in Sec.~\ref{sec:universal}. The sweet spot is in fact a minimum of speed: $V_T$ has a local minimum there by Eq.~\eqref{eq:VTwell}, so the rate rises with bias. The sweet spot remains the optimal operating point because first-order flux-noise sensitivity and the longitudinal modulation both vanish there.

\subsection{First-order flux noise and the quiet window}\label{sec:noise}

The dephasing time from quasistatic Gaussian flux noise follows from the slope of the transition frequency with flux. We define
\begin{equation}
\begin{aligned}
S(\varphi_x)&=\frac{\partial f_{01}}{\partial(\Phi_{\rm ext}/\Phi_0)}
=\pi\left|\frac{\partial f_{01}}{\partial\varphi_x}\right|\\
&=\frac{\pi}{h}\left|\Big\langle e\Big|\frac{\partial H}{\partial\varphi_x}\Big|e\Big\rangle
-\Big\langle g\Big|\frac{\partial H}{\partial\varphi_x}\Big|g\Big\rangle\right|,
\end{aligned}
\label{eq:S}
\end{equation}
where the last equality is the Hellmann-Feynman theorem, which turns the eigenvalue derivative into the expectation value of $\partial H/\partial\varphi_x$. Near the sweet spot $f_{01}(\varphi_x)=f_{01}(0)+a\varphi_x^2+\cdots$ with $a=-0.9801\,\mathrm{GHz}$ per unit $\varphi_x$; hence $S(\varphi_x)\approx S_0\varphi_x$ with $S_0=2\pi|a|=6.16\,\mathrm{GHz}$, and the second derivative $f''=d^2f_{01}/dx^2$ with respect to the dimensionless flux $x=\Phi_{\rm ext}/\Phi_0$ is $f''=-\pi S_0=-19.35\,\mathrm{GHz}$ at the sweet spot. The exact curve from Eq.~\eqref{eq:S} is used at all biases.

We take a conservative $1/f$ flux-noise amplitude $A_\Phi=10\,\mu\Phi_0/\sqrt{\mathrm{Hz}}$ at $1\,\mathrm{Hz}$, above the $6.4$ to $6.9\,\mu\Phi_0/\sqrt{\mathrm{Hz}}$ measured for the single-line device of Ref.~\cite{dalton2026}. Over the reference frequency window from $f_{\rm low}=1\,\mathrm{kHz}$ to $f_{\rm high}=1\,\mathrm{GHz}$, the quasistatic standard deviation of the dimensionless flux $x=\Phi_{\rm ext}/\Phi_0$ is $\sigma_x=(A_\Phi/\Phi_0)\sqrt{\ln(f_{\rm high}/f_{\rm low})}=3.7\times10^{-5}$. The first-order dephasing time is
\begin{equation}
T_\varphi^*(\varphi_x)=\frac{1}{2\pi S(\varphi_x)\sigma_x},
\label{eq:Tphi}
\end{equation}
defined by the $1/\sqrt{e}$ point of the Gaussian coherence envelope $\exp[-t^2/(2T_\varphi^{*2})]$ and capped at the second-order floor of Eq.~\eqref{eq:Tfloor}.

At second order the flux-induced frequency shift is $\delta f=\frac12 f''\,\delta x^2$; averaging the resulting phase over a Gaussian flux distribution gives the envelope $(1+u^2)^{-1/4}$ with $u=2\pi|f''|\sigma_x^2 t$. Setting the coherence to its $1/\sqrt{e}$ value gives the consistent floor
\begin{equation}
T_{\rm floor}=\frac{\sqrt{e^2-1}}{2\pi|f''|\sigma_x^2}.
\label{eq:Tfloor}
\end{equation}
The floor assumes quasistatic Gaussian $1/f$ flux noise~\cite{yoshihara2006} over the reference window. At the sweet spot $S$ vanishes at first order, so $T_\varphi^*$ reaches $T_{\rm floor}$, which is $15.19\,\mathrm{ms}$ for the baseline device; near the upper sweet spot $T_\varphi^*$ falls as $1/|\varphi_x^0|$.

The flux channel has its own relaxation through the same mutual inductance $M$ and the same $50\,\Omega$ source. With $\kappa_\Phi=dE_{J\Sigma}\pi m_{01}/\Phi_0$ the matrix element of $\partial H/\partial\Phi$ between $|g\rangle$ and $|e\rangle$, and the zero-temperature voltage noise $S_{VV}=2R_0\hbar\omega$ for $\omega>0$~\cite{clerk2010}, the short-circuit current-noise spectrum is $S_{II}=2\hbar\omega_q/R_0$, and the golden-rule estimate of Koch et al.~\cite{koch2007} for the asymmetric transmon, which ties the decay rate to this matrix element and to the noise spectrum at the transition frequency, gives
\begin{equation}
\Gamma_1^Z=\frac{2\kappa_\Phi^2M^2\omega_q}{\hbar R_0},\qquad T_1^Z=\frac{1}{\Gamma_1^Z}.
\label{eq:GammaZ}
\end{equation}
The reference device with $d=0.50$ and $M=5\,\mathrm{pH}$ gives $T_1^Z=0.368\,\mathrm{ms}$. Since $f_R^Z\propto d$ and $T_1^Z\propto1/d^2$, the contrast values are $9.20\,\mathrm{ms}$ at $d=10\%$ and $1.02\,\mathrm{ms}$ at $d=30\%$, while $d=5\%$ gives $36.8\,\mathrm{ms}$, above its second-order floor of $11.4\,\mathrm{ms}$, so there flux noise caps the lifetime before the port does.

We define the quiet window as the idle-coherence bias range over which the first-order dephasing time exceeds the port-relaxation time, $T_\varphi^*(\Delta\Phi)>T_1^Z$. Inside it flux-noise dephasing is slower than port relaxation; outside it flux-noise dephasing is the faster limit. The window describes idle coherence; the gate-level bias tolerance is wider and is evaluated in Sec.~\ref{sec:openbudget}.

The worst-case quasistatic half-width follows from $T_\varphi^*(\varphi_x^0)=T_1^Z(d)$: $\Delta\Phi=6.04\times10^{-4}\,\Phi_0$ for the baseline $d=50\%$, $1.79\times10^{-4}\,\Phi_0$ for $d=30\%$, and $1.83\times10^{-5}\,\Phi_0$ for $d=10\%$, while $d=5\%$ never satisfies the inequality and has no window. With a larger asymmetry $T_1^Z$ shortens faster than the first-order sensitivity changes, so the window widens. In Fig.~\ref{fig:tradeoff}(b) the $T_\varphi^*$ curve crosses the horizontal $T_1^Z$ lines at these half-widths, which separate the quiet window on the left from the bias range in which flux noise is the faster limit. A bias offset of $10^{-3}\,\Phi_0$, about 1.7 times the baseline half-width, lowers $T_\varphi^*$ from $15.19\,\mathrm{ms}$ to $0.22\,\mathrm{ms}$, below the baseline $T_1^Z=0.368\,\mathrm{ms}$, and lowers the coherence-budget proxy of Sec.~\ref{sec:gatecount} from $4.81\times10^4$ to about $2.9\times10^4$. Modulating the flux away from the sweet spot exposes the qubit to this first-order dephasing, an effect noted for modulated transmons by Didier et al.~\cite{didier2018}.

The half-width is insensitive to the noise bandwidth, which enters only through a logarithm, and scales as $1/A_\Phi$ with the noise amplitude. A Ramsey or echo sequence filters the noise above $1/T$ and widens the window to several times the quasistatic value. Appendix~\ref{app:E} gives both scans and the filter calculation; the values quoted below use the reference window as a common design baseline.

The open-system estimates of Sec.~\ref{sec:multilevel} use the Lindblad master equation, the density-matrix equation of motion with incoherent jumps. Its pure-dephasing terms take the effective Markovian rate $\gamma_\varphi=1/T_\varphi^*$, a design baseline in place of a dynamical simulation of non-Markovian $1/f$ noise; because the Gaussian envelope reaches $1/e$ only at $\sqrt2\,T_\varphi^*$, this choice overestimates the dephasing during a short gate.

In the idle state the operating point is first-order insensitive to flux noise; noise coupling during the driven gate is weaker still. Along a driven trajectory $\varphi_x(t)=\varphi_d(t)+\delta\varphi_n(t)$, the sum of the drive $\varphi_d$ and the noise $\delta\varphi_n$, expanding Eq.~\eqref{eq:H} gives $\partial H/\partial\varphi_x|_{\varphi_x(t)}=E_{J\Sigma}\sin\varphi_x(t)\cos\hat\varphi-dE_{J\Sigma}\cos\varphi_x(t)\sin\hat\varphi$. At $\varphi_d=0$ the first term vanishes, and the second term, $-dE_{J\Sigma}\sin\hat\varphi$, has no diagonal elements at the sweet spot.

During the gate $\varphi_d(t)\neq0$ and the first term adds a transient longitudinal coupling. At the pulse peak, where the drive phase is $\varphi_{\rm pk}$, its diagonal frequency difference is $E_{J\Sigma}\sin\varphi_{\rm pk}\,[\langle e|\cos\hat\varphi|e\rangle-\langle g|\cos\hat\varphi|g\rangle]\simeq-22.8\,\mathrm{MHz}$ per rad, which with the quasistatic $\sigma_\varphi=\pi\sigma_x=1.16\times10^{-4}$ gives an instantaneous jitter of about $2.6\,\mathrm{kHz}$. This term oscillates at $f_d$ and averages over the gate, and the off-diagonal part of $\cos\hat\varphi$ has no $g$-$e$ matrix element at the sweet spot. The second term multiplies the noise by the drive amplitude. Its static part, a detuning or amplitude error, is bounded by Fig.~\ref{fig:robust}; its stochastic part, the noise of the arbitrary waveform generator that produces the pulse, lies outside the Lindblad model.

\subsection{Speed-to-loss relation for reflecting reference ports}\label{sec:universal}

Dividing the squared Rabi frequency by the relaxation rate cancels the coupling and the mutual inductance:
\begin{equation}
\frac{(\Omega_R^Z)^2}{\Gamma_1^Z}=\frac{I_0^2}{S_{II}}=\frac{4P_{\rm chip}}{\hbar\omega_q},
\label{eq:universal}
\end{equation}
with $\Omega_R^Z=2\pi f_R^Z$ the angular Rabi frequency and $\omega_q=2\pi f_{01}$ the qubit angular frequency. The left side contains only physical quantities of the flux channel and the right side only the incident power and frequency at the chip reference plane. With $P_{\rm chip}=-72.9\,\mathrm{dBm}$ and $\omega_q/2\pi=4.9905\,\mathrm{GHz}$, the flux channel gives $f_R^Z=65.3560\,\mathrm{MHz}$, $\Gamma_1^Z=2.718\times10^3\,\mathrm{s}^{-1}$, and $(\Omega_R^Z)^2/\Gamma_1^Z=6.20378\times10^{13}\,\mathrm{rad}^2/\mathrm{s}$, identical to $4P_{\rm chip}/(\hbar\omega_q)$ as the algebraic identity requires.

For a capacitive reference we use the same device with a $40\,\mathrm{aF}$ coupling capacitance $C_d$ and an open-circuited $50\,\Omega$ port modeled as a $50\,\Omega$ resistor as in Sank~\cite{sank2014}: for incident power $P_{\rm chip}$ the open-end voltage amplitude is $V_{\rm th}=\sqrt{8P_{\rm chip}R_0}$, and with the noise convention of Eq.~\eqref{eq:GammaZ} the voltage-noise spectrum is $2\hbar\omega_qR_0$. Using the exact charge-basis matrix element $n_{01}=|\langle g|\hat n|e\rangle|=1.2037$ gives the cyclic Rabi frequency $f_R^{\rm XY}=37.05\,\mathrm{MHz}$ and the relaxation time $T_1^{\rm XY}=1.145\,\mathrm{ms}$ from the same golden-rule rate as in Eq.~\eqref{eq:GammaZ}, with $(\Omega_R^{\rm XY})^2T_1^{\rm XY}=6.20378\times10^{13}\,\mathrm{rad}^2/\mathrm{s}$. The two ratios agree because both channels are driven through reflecting $50\,\Omega$ ports at the same incident power and see the same noise, and because in each channel the coupling matrix element cancels between the squared Rabi frequency and the relaxation rate.

The factor of four in Eq.~\eqref{eq:universal} is the quantum limit of a single-mode port at zero temperature. A passive change of the port coupling scales the drive and the terminating noise together, so it changes $\Omega_R^Z$ and $\Gamma_1^Z$ but leaves their ratio fixed; the reflecting short and open terminations of the reference ports are two such cases. A filter at the drive frequency cannot change the ratio either, because it attenuates the drive and the quantum-limit noise together. Escaping the relation requires moving the drive to another frequency, as in the subharmonic flux drive of a fluxonium~\cite{schirk2025}, or engineering the port topology.

Equation~\eqref{eq:universal} holds under five explicit conditions: each reference port is an ideal $50\,\Omega$ source whose line ends in an ideal short for the inductive coupler or an ideal open circuit for the capacitive coupler, so that the tone is fully reflected and its standing wave doubles the amplitude at the qubit; the temperature is zero; each port supports a single mode with frequency-independent impedance; the same port carries both the drive and the relaxation; and the drive is in the weak-drive, two-level, rotating-wave regime in which $\Omega_R^Z$ and $\Gamma_1^Z$ are defined. Strong-drive dressing modifies the relation, so Eq.~\eqref{eq:universal} holds as a reference-port relation only for the ideal lines defined by these conditions.

At finite temperature the symmetrized noise $2R_0\hbar\omega$ is multiplied by $1+2n_{\rm th}$: relaxation acquires the factor $1+n_{\rm th}$, and thermal excitation adds a rate $n_{\rm th}\Gamma_1$. At equal photon occupancy the flux channel's thermal excitation rate is 3.11 times the capacitive one, so for the same thermal excitation error the Z line requires about $4.9\,\mathrm{dB}$ more microwave attenuation than a capacitive XY line, as quantified in Sec.~\ref{sec:stability}. A frequency-dependent impedance or a multiport network violates the last two conditions above and changes the ratio; in particular, a port that relaxes the qubit without driving it lowers the squared Rabi frequency per unit relaxation rate.

The comparison can be made concrete for the 15 ns SX gate of Sec.~\ref{sec:pulse}, the $\pi/2$ rotation about $X$, the $x$ axis of the Bloch sphere, with a cosine envelope. At the reference port and incident power $P_{\rm chip}=-72.9\,\mathrm{dBm}$, the flux channel has $f_R^Z=65.36\,\mathrm{MHz}$ and $T_1^Z=0.368\,\mathrm{ms}$, while the $40\,\mathrm{aF}$ capacitive channel has $f_R^{\rm XY}=37.05\,\mathrm{MHz}$ and $T_1^{\rm XY}=1.145\,\mathrm{ms}$; both satisfy the same speed-to-loss relation of Eq.~\eqref{eq:universal}. The SX pulse requires a peak cyclic Rabi frequency $26.18\,\mathrm{MHz}$; with the same pulse shape and $T=15\,\mathrm{ns}$, the flux gate uses a peak power $8.0\,\mathrm{dB}$ below the reference, while the capacitive gate sits $3.0\,\mathrm{dB}$ below it and therefore needs $5\,\mathrm{dB}$ more peak power than the flux gate, because $f_R\propto\sqrt{P}$.

At equal power the flux gate is faster while its port-limited lifetime is correspondingly shorter; at equal gate duration the two channels need different powers. Running the same five-level optimization with the charge drive on the $40\,\mathrm{aF}$ port at the same $T=15\,\mathrm{ns}$ waveform shape gives unitary process infidelity $1.23\times10^{-7}$ and leakage $1.10\times10^{-7}$, and with port relaxation at $T_1^{\rm XY}=1.145\,\mathrm{ms}$, Lindblad process and average gate infidelities $6.66\times10^{-6}$ and $4.48\times10^{-6}$. The leakage at a fixed Rabi frequency differs modestly between the channels through the matrix-element ratio, $r=1.313$ for flux driving and $1.379$ for charge driving, while the optimal coefficient of derivative removal by adiabatic gate, DRAG, is common to both.

What the flux gate offers is the reuse of an existing Z-line port, with no capacitive port and no added coupling capacitance; the island capacitance $C_\Sigma$ is unchanged. Both channels tie speed to the same Purcell loss, the modification of a qubit's spontaneous emission by its electromagnetic environment~\cite{houck2008}, and engineering that environment, for example with an artificial giant atom~\cite{hu2024}, offers a complementary route to suppress the loss. The Z line itself carries a heavily attenuated microwave arm and a diplexer, the combiner that joins a dc bias and a microwave tone on one line, as quantified in Sec.~\ref{sec:stability}.

The model assumes that the Z line couples to the SQUID only inductively, with no stray capacitance to the island; this is an ideal circuit assumption rather than a consequence of a device geometry. A stray capacitance $C_{\rm str}$ to the island opens a conventional capacitive drive. Normalized to the $40\,\mathrm{aF}$ reference electrode of the capacitive channel, which gives $37.05\,\mathrm{MHz}$ at the same incident power, $1\,\mathrm{aF}$ would give about $0.93\,\mathrm{MHz}$ in the open-port limit. Isolating the inductive channel for the symmetry test of Sec.~\ref{sec:signatures}, by keeping this parasitic rate below $1\%$ of the baseline $65.36\,\mathrm{MHz}$ flux rate, requires $C_{\rm str}\lesssim0.71\,\mathrm{aF}$ in that worst case; a shorted inductive termination suppresses the line voltage and relaxes the bound, and an electromagnetic design with a measured bound is needed.

For the gate itself a stray capacitance adds a charge drive alongside the flux drive, a component of the same form as the DRAG quadrature, so it shifts the optimal DRAG coefficient and the amplitude instead of closing the channel. The single-line device of Ref.~\cite{dalton2026} has a simulated $5.1\,\mathrm{fF}$ from its line to the island, which places the tight bound on the symmetry test rather than on gate operation.

\subsection{Gate count and the asymmetry knob}\label{sec:gatecount}

As a simplified coherence-budget proxy, define $N_\pi=2f_R^Z\min(T_1^Z,T_\varphi^*)$, since a $\pi$ rotation requires a duration $1/(2f_R^Z)$. It is not a rigorous gate count or a randomized-benchmarking number: it assigns the full coherence budget to one dominant decoherence channel and ignores leakage, the ac-Stark shift of the transition frequency under driving, and pulse imperfections. As a check, the product of an exponential relaxation envelope and the Gaussian noise-dephasing envelope, $\exp(-t/T_1^Z)\exp[-t^2/(2T_\varphi^{*2})]$, has a $1/e$ time $t_c$ solving $t_c/T_1^Z+t_c^2/(2T_\varphi^{*2})=1$; the corresponding proxy $2f_R^Z t_c$ peaks at $d=8.05\%$ with $1.98\times10^5$ instead of $d=8.95\%$ with $2.69\times10^5$. Both proxies place the trade-off in the few-percent to ten-percent range.

\begin{figure*}[!t]
\includegraphics[width=\textwidth]{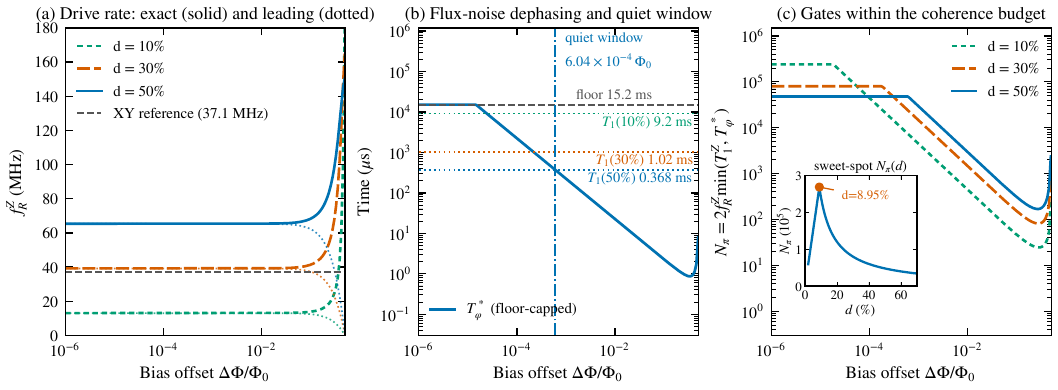}
\caption{Speed and coherence of the flux channel against the bias offset $\Delta\Phi/\Phi_0$ from the upper sweet spot. (a) Cyclic drive rate $f_R^Z$ at fixed incident power $P_{\rm chip}=-72.9\,\mathrm{dBm}$ and $M=5\,\mathrm{pH}$ for $d=10\%$, $30\%$, and $50\%$: solid curves use the exact matrix element of Eq.~\eqref{eq:VT} and dotted curves the leading-order envelope of Eq.~\eqref{eq:VTlead}, and the dashed gray line is the $37.1\,\mathrm{MHz}$ of a $40\,\mathrm{aF}$ capacitive port on the same device. The exact rate is lowest at the sweet spot and rises with bias, whereas the envelopes decrease to zero at the lower sweet spot. (b) For the baseline $d=50\%$, the dephasing time $T_\varphi^*$ under quasistatic $1/f$ flux noise from Eq.~\eqref{eq:Tphi}, shown as the curve and capped at $T_{\rm floor}=15.19\,\mathrm{ms}$, and the port relaxation times $T_1^Z$ for the three asymmetries, shown as horizontal lines. The curve lies on its floor at the sweet spot, falls as $1/\Delta\Phi$, and turns up again at the lower sweet spot. The quiet window of a given $d$ is the bias range in which the curve lies above its $T_1^Z$ line; it extends to $6.04\times10^{-4}\,\Phi_0$ for $d=50\%$, where the dash-dotted line stands. (c) Coherence-budget proxy $N_\pi=2f_R^Z\min(T_1^Z,T_\varphi^*)$, the number of $\pi$ rotations that fit into the shorter of $T_1^Z$ and $T_\varphi^*$: it is flat inside the quiet window and falls as $1/\Delta\Phi$ outside it. Inset: $N_\pi$ at the sweet spot against $d$, with maximum $2.69\times10^5$ at $d=8.95\%$.}
\label{fig:tradeoff}
\end{figure*}

At the sweet spot $T_\varphi^*$ reaches the second-order floor, $f_R^Z\propto d$, and $T_1^Z\propto1/d^2$. The floor itself depends on $d$ through the dispersion curvature; it is $15.19\,\mathrm{ms}$ at $d=50\%$ and $11.51\,\mathrm{ms}$ at $d=10\%$. For $d$ above the optimum, $T_1^Z$ limits the proxy and $N_\pi\propto1/d$; for $d$ below it, $T_\varphi^*$, capped by the second-order floor, limits the proxy and $N_\pi\propto d$. The peak of this proxy occurs at $T_1^Z(d)=T_{\rm floor}(d)$, which gives $d=8.95\%$, and the numerical scan gives $N_\pi^{\max}=2.69\times10^5$ there, the peak in the inset of Fig.~\ref{fig:tradeoff}(c). At this optimum $T_1^Z$ equals the floor, so the quiet window closes; a larger $d$ keeps a finite window at the cost of a lower proxy count. At $d=10\%$ one finds $N_\pi=2.40\times10^5$, at $d=5\%$ $N_\pi=1.49\times10^5$, at $d=30\%$ $N_\pi=8.01\times10^4$, and at the baseline $d=50\%$ $N_\pi=4.81\times10^4$. A small $d$ near the proxy optimum favors lifetime-limited coherence, whereas a larger $d$ favors fast single gates; both follow from the same speed-to-loss relation, Eq.~\eqref{eq:universal}.

Operating at the proxy optimum therefore leaves no tolerance for flux-bias drift, and practical devices favor a larger asymmetry such as the $d=50\%$ baseline to retain a finite quiet window at the cost of a lower proxy count. These optima assume that intrinsic material loss does not cap the lifetime below $T_1^Z$, the Purcell limit of the Z-line port. If material loss dominates instead, the total lifetime saturates at the material value for all $d$ with $T_1^Z\gg T_1^{\rm mat}$; then $N_\pi\approx2f_R^Z T_1^{\rm mat}$ grows linearly with $d$, the $d\approx9\%$ optimum disappears, and the coherence-budget optimum moves to the largest asymmetry for which $T_1^Z$ still exceeds $T_1^{\rm mat}$, set by $T_1^Z(d)=T_1^{\rm mat}$. In that material-limited regime the speed-to-loss relation of Eq.~\eqref{eq:universal} no longer fixes the total $T_1$. Thermal photons cap $d$ from above: at equal photon occupancy the flux-channel thermal excitation rate is $3.11$ times the capacitive rate, see Sec.~\ref{sec:stability}.

\section{Multilevel leakage and DRAG single-qubit gates}\label{sec:multilevel}

Strong driving engages the third level, so the single-qubit gate requires a multilevel and pulse-level treatment. The transverse operator that drives $|g\rangle\leftrightarrow|e\rangle$ also drives $|e\rangle\leftrightarrow|f\rangle$, and the gate must be shaped against that leakage. Throughout this section, $\tilde\alpha=\alpha/2\pi$ is the cyclic anharmonicity, $\alpha$ its angular counterpart, and $d=(E_{J1}-E_{J2})/E_{J\Sigma}$ is the junction asymmetry.

\subsection{How the third level breaks the selection rule}\label{sec:thirdlevel}

The two-level picture fails under strong drive. The odd term $-dE_{J\Sigma}\sin\varphi_x\sin\hat\varphi$ has matrix elements $m_{01}$ between $|g\rangle$ and $|e\rangle$ and $m_{12}$ between $|e\rangle$ and $|f\rangle$, while the even term $\cos\hat\varphi$ connects $|g\rangle$ and $|f\rangle$ with matrix element $m_{02}^{\cos}=\langle g|\cos\hat\varphi|f\rangle=0.1127$ at the sweet spot. Because the same odd term couples $|e\rangle$ and $|f\rangle$ with detuning $\tilde\alpha=f_{12}-f_{01}$, a flux drive at $f_d=f_{01}$ leaks population into $|f\rangle$; this is the main error of fast single-qubit gates and is addressed with DRAG in Sec.~\ref{sec:pulse}.

The even-parity states $|g\rangle$ and $|f\rangle$ also support two lines. At the sweet spot the first-harmonic flux drive is the odd operator $\sin\hat\varphi$, so the single-photon line at $f_{02}$ has matrix element $|m_{02}^{\sin}|=6.6\times10^{-16}$ and is parity-forbidden for this drive; the $\cos\hat\varphi$ matrix element enters only at second order in the flux swing. The two-photon line at $f_{02}/2=f_{01}+\tilde\alpha/2=4.8705\,\mathrm{GHz}$, which lies $120.1\,\mathrm{MHz}$ below $f_{01}$ for the reference device, is opened by a second-order virtual visit to $|e\rangle$, the flux-driven two-photon process that also appears in the perturbation theory of Didier et al.~\cite{didier2018}. An experiment must therefore pin the drive frequency at $f_{01}$ and keep the drive amplitude below the two-photon transfer regime of Sec.~\ref{sec:phase}.

\subsection{Three-level rotating-wave phase diagram}\label{sec:phase}

\begin{figure*}[!t]
\includegraphics[width=\textwidth]{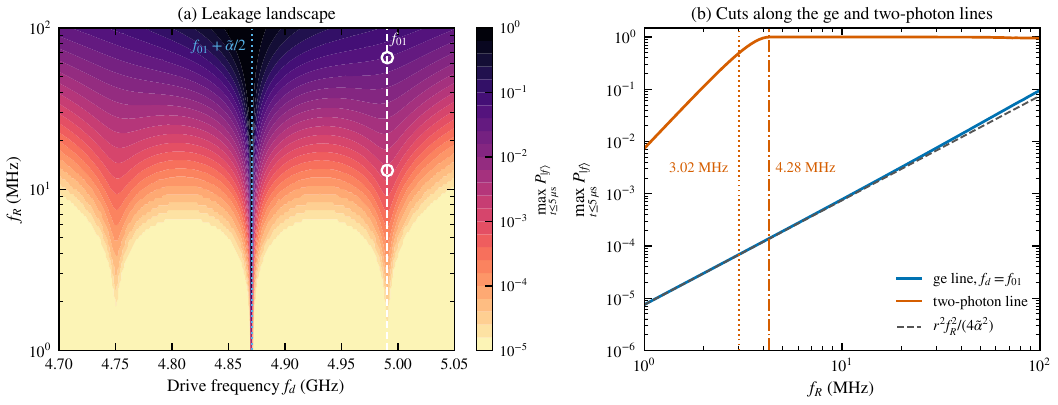}
\caption{Leakage into the second excited state for sweet-spot transverse flux driving in the three-level rotating-wave model with $r=m_{12}/m_{01}=1.313$. (a) Peak $|f\rangle$ population within a $5\,\mu\mathrm{s}$ window on a log color scale, against drive frequency $f_d$ and cyclic Rabi frequency $f_R$. Leakage is confined to two vertical resonances: on the ge line $f_d=f_{01}$, the white dashed line, the qubit reaches $|f\rangle$ through $|e\rangle$, and on the two-photon line $f_d=f_{01}+\tilde\alpha/2=4.8705\,\mathrm{GHz}$, the blue dotted line, it reaches $|f\rangle$ directly. The faint maximum near $f_{12}=f_{01}+\tilde\alpha=4.750\,\mathrm{GHz}$ is the single-photon $|e\rangle\to|f\rangle$ line. White circles mark the operating points at $P_{\rm chip}=-72.9\,\mathrm{dBm}$ for $d=10\%$ with $f_R=13.1\,\mathrm{MHz}$ and $d=50\%$ with $f_R=65.4\,\mathrm{MHz}$. (b) The same quantity along the two lines against $f_R$: on the ge line it grows as $f_R^2$ and follows Eq.~\eqref{eq:Pfge}, the gray dashed curve, and on the two-photon line it reaches one half and unity at $f_R=3.02$ and $4.28\,\mathrm{MHz}$, marked by vertical lines, and stays at unity above.}
\label{fig:phase}
\end{figure*}

In the $\{|g\rangle,|e\rangle,|f\rangle\}$ truncation of the sweet-spot eigenbasis we use cyclic frequencies in MHz and denote the cyclic Rabi frequency by $f_R$. For a drive with amplitude $f_R$ at frequency $f_d$, the rotating-frame Hamiltonian is
\begin{equation}
\frac{H_{\rm rot}}{h}=
\begin{pmatrix}
0 & f_R/2 & 0\\
f_R/2 & f_{01}-f_d & r f_R/2\\
0 & r f_R/2 & 2f_{01}+\tilde\alpha-2f_d
\end{pmatrix}.
\end{equation}
The observable is the peak $|f\rangle$ population within a $5\,\mu\mathrm{s}$ window, $\max_{t\le5\mu\mathrm{s}}|\langle f|e^{-i2\pi (H_{\rm rot}/h)t}|g\rangle|^2$. Scanning $f_d\in[4.70,5.05]\,\mathrm{GHz}$ and $f_R\in[1,100]\,\mathrm{MHz}$ gives the map of Fig.~\ref{fig:phase}(a). Leakage is negligible except along two vertical resonances: the ge line at $f_d=f_{01}$, where $|f\rangle$ is populated through $|e\rangle$, and the two-photon line at $f_d=f_{02}/2$, where it is populated directly. The gate operates on the first, whose leakage it must suppress.

Each resonance has a closed-form leakage law. On the ge line, the $|g\rangle\leftrightarrow|e\rangle$ resonance at $f_d=f_{01}$, the state $|e\rangle$ couples to $|f\rangle$ with matrix element $r f_R/2$ at detuning $\tilde\alpha$, so second-order perturbation theory gives
\begin{equation}
P_f^{\rm ge}\approx\left(\frac{r f_R}{2\tilde\alpha}\right)^2=\frac{r^2 f_R^2}{4\tilde\alpha^2}
\xrightarrow[r=\sqrt{2}]{\text{oscillator}}
\frac{f_R^2}{2\tilde\alpha^2}.
\label{eq:Pfge}
\end{equation}
At $f_R=5$, $10$, and $30\,\mathrm{MHz}$, the numerical cuts, sampled at $1\,\mathrm{ns}$, are $1.907\times10^{-4}$, $7.777\times10^{-4}$, and $7.459\times10^{-3}$, while Eq.~\eqref{eq:Pfge} gives $1.869\times10^{-4}$, $7.476\times10^{-4}$, and $6.728\times10^{-3}$, with deviations of $2.1\%$, $4.0\%$, and $10.9\%$; the deviations grow with the drive because of higher-order Stark corrections and indirect $|g\rangle\leftrightarrow|f\rangle$ mixing. Five-level lab-frame simulations on the same exact charge-basis eigenstates, with the full $\cos\varphi_x(t)$ and $\sin\varphi_x(t)$ and no rotating-wave approximation, give $1.997\times10^{-4}$, $8.115\times10^{-4}$, and $7.882\times10^{-3}$ at the same three drive points, $4.4\%$ to $5.7\%$ above the three-level values, and change by less than $0.4\%$ when the time step is halved or a sixth level is added.

On the two-photon line, the second-order effective coupling for $|g\rangle\to|f\rangle$ is
\begin{equation}
g_{\rm eff}=\frac{(f_R/2)(r f_R/2)}{\Delta_1}=\frac{r f_R^2}{4\Delta_1},
\end{equation}
with $\Delta_1=|\tilde\alpha|/2=120.1\,\mathrm{MHz}$. The population within the observation window $T_{\rm w}=5\,\mu\mathrm{s}$ is $\sin^2(2\pi g_{\rm eff}T_{\rm w})$. The line is fully open when $g_{\rm eff}T_{\rm w}=1/4$, corresponding to unit peak population, and half-open when $g_{\rm eff}T_{\rm w}=1/8$, corresponding to a peak population of one half. These conditions give the analytic full-transfer and half-transfer amplitudes $f_R^{\rm full}=\sqrt{\Delta_1/(rT_{\rm w})}=4.28\,\mathrm{MHz}$ and $f_R^{\rm half}=3.02\,\mathrm{MHz}$; the numerical scan, with the drive frequency optimized within $1.5\,\mathrm{MHz}$ of the Stark-shifted line at each amplitude, gives a half-transfer amplitude of $3.024\,\mathrm{MHz}$, within $0.1\%$ of the analytic result, and confirms full transfer at the full-transfer amplitude.

In the five-level lab-frame model at the fixed nominal frequency the half-transfer amplitude is $3.013\,\mathrm{MHz}$, within $0.4\%$ of the analytic value, and the peak $|f\rangle$ population at $f_R=4.276\,\mathrm{MHz}$ reaches $0.998$. Because $g_{\rm eff}\propto f_R^2$, these characteristic amplitudes scale as $T_{\rm w}^{-1/2}$; the quoted values use the $5\,\mu\mathrm{s}$ window of Fig.~\ref{fig:phase}. For a chosen gate duration the leakage criteria are the coupling $g_{\rm eff}$ and the detuning from the two-photon line, not the amplitudes quoted for the $5\,\mu\mathrm{s}$ window. Figure~\ref{fig:phase}(b) shows both cuts against $f_R$: the ge line rises as $f_R^2$ and follows the perturbative law to within the deviations quoted above, and the two-photon line reaches unity at $4.28\,\mathrm{MHz}$ and stays there.

We define the operating region as the range of drive frequency and amplitude around the operating point in which the upper-level population stays within a prescribed leakage error budget. The operating point sits on the ge line, and the drive frequency is pinned at $f_{01}$, $120.1\,\mathrm{MHz}$ above the two-photon line, while the amplitude is set by the desired gate speed and the ge-line leakage budget. At $P_{\rm chip}=-72.9\,\mathrm{dBm}$, the drive rate from Eq.~\eqref{eq:OmegaR} gives a raw ge-line leakage from Eq.~\eqref{eq:Pfge} of $0.13\%$ at $d=10\%$ with $f_R=13.07\,\mathrm{MHz}$, $1.1\%$ at $d=30\%$ with $39.2\,\mathrm{MHz}$, and $3.2\%$ at the baseline $d=50\%$ with $65.4\,\mathrm{MHz}$. The baseline value must be suppressed by the DRAG pulse of Sec.~\ref{sec:pulse}.

Five-level lab-frame checks along the ge line and the two-photon cut agree with the three-level phase diagram of Fig.~\ref{fig:phase}. To test whether other resonances enter the operating neighborhood, we also scan the five-level model from 4.5 to 5.2 GHz at $f_R=30$ and $65\,\mathrm{MHz}$ in a $1\,\mu$s window. The largest high-level population in this coarse scan occurs at the 4850 MHz grid point, 20.5 MHz from the two-photon line at 4870.5 MHz, reaching 0.019 at 30 MHz and 0.25 at 65 MHz; the centers expected for three- and four-photon transitions to the third and fourth excited states, at $f_{03}/3=4743$ and $f_{04}/4=4605\,\mathrm{MHz}$ with $f_{03}$ and $f_{04}$ the frequencies of those states, show no resolved peak above this two-photon tail. The operating region near $f_{01}$ is therefore clear of further resonances within the checked range.

\subsection{Pulse convention and rotating frame}\label{sec:pulse}

The flux gate is driven by an in-phase and quadrature modulation at carrier frequency $f_d$,
\begin{equation}
\begin{aligned}
\frac{H_{\rm drive}(t)}{h}
&=\big[A_x(t)\cos(2\pi f_d t)\\
&\quad+A_y(t)\sin(2\pi f_d t)\big]\sin\hat\varphi,
\end{aligned}
\label{eq:driveIQ}
\end{equation}
with $A_y(t)=\beta\dot A_x(t)$, where $A_x$ is the in-phase envelope in cyclic-frequency units, $A_y$ is the quadrature envelope, and $\beta\equiv A_y/\dot A_x$ is the DRAG coefficient with units of time. The complex envelope is $\mathcal A(t)=A_x(t)-iA_y(t)$, so that $\operatorname{Re}[\mathcal A(t)e^{i2\pi f_d t}]$ gives the two carrier quadratures of Eq.~\eqref{eq:driveIQ}, and the cyclic Rabi frequency is $f_R(t)=m_{01}A_x(t)$. Adding $A_y=\beta\dot A_x$ gives the flux version of DRAG~\cite{motzoi2009,gambetta2011}; fast flux pulses shaped to interfere leakage paths have also achieved conditional-phase gates in weakly anharmonic transmons~\cite{rol2019}.

The numerical pulses use the centered cosine/sine envelope $s(t)=\cos(\pi(t-T/2)/T)$ for $0\le t\le T$ and $s(t)=0$ otherwise, with $A_x(t)=A_0 s(t)$ and $A_y(t)=\beta A_0\dot{s}(t)$. Its area is $\int_0^T s(t)\,dt=2T/\pi$. A $\pi/2$ rotation about $X$, the SX gate, requires $\int f_R(t)\,dt=1/4$, which gives the peak cyclic Rabi frequency $f_R^{\rm peak}=\pi/(8T)=26.18\,\mathrm{MHz}$ at $T=15\,\mathrm{ns}$. Time is measured in ns and amplitudes in GHz, so $\beta$ is quoted in ns; the optimal value derived in Sec.~\ref{sec:beta} is $\beta^*=1/(2\pi|\tilde\alpha|)$.

In the three-level rotating frame, the Hamiltonian is
\begin{equation}
\frac{H_{\rm rot}(t)}{h}=
\begin{pmatrix}
0 & \frac{m_{01}}{2}\mathcal A(t) & 0\\
\frac{m_{01}}{2}\mathcal A^*(t) & f_{01}-f_d & \frac{m_{12}}{2}\mathcal A(t)\\
0 & \frac{m_{12}}{2}\mathcal A^*(t) & 2f_{01}+\tilde\alpha-2f_d
\end{pmatrix}.
\label{eq:HrotDrag}
\end{equation}

The target gate is the SX gate with $V_{\rm id}=e^{-i(\pi/4)\sigma_x}=(I-i\sigma_x)/\sqrt2$ in the $|g\rangle,|e\rangle$ subspace. Let $U$ be the implemented three-level unitary and $U_{\rm pro}$ its restriction to the $\{|g\rangle,|e\rangle\}$ subspace. For a unitary gate the projected process infidelity is $1-F_{\rm pro}$ with $F_{\rm pro}=\tfrac14|\mathrm{Tr}(V_{\rm id}^\dagger U_{\rm pro})|^2$. For the open-system map $\mathcal E$ we use the same normalization evaluated on the qubit subspace, $F_{\rm pro}=\tfrac14\sum_{j,k\in\{g,e\}}\langle j|V_{\rm id}^\dagger\mathcal E(|j\rangle\langle k|)V_{\rm id}|k\rangle$, which reduces to the unitary expression when $\mathcal E$ is unitary and equals unity for the ideal map; the four operator-basis inputs $|g\rangle\langle g|$, $|g\rangle\langle e|$, $|e\rangle\langle g|$, and $|e\rangle\langle e|$ carry the same information as the four states $|g\rangle$, $|e\rangle$, $|+\rangle$, and $|+i\rangle$.

The leakage is $L=1-\tfrac12\sum_{\psi\in\{g,e\}}\mathrm{Tr}[\Pi\mathcal E(|\psi\rangle\langle\psi|)]$, the average population outside the qubit subspace at the end of the gate, where $\Pi=|g\rangle\langle g|+|e\rangle\langle e|$; in the closed-system five- and six-level simulations it is dominated by $|f\rangle$. The average gate fidelity is $F_{\rm avg}=(2F_{\rm pro}+1-L)/3$. The pulse calibration minimizes $1-F_{\rm pro}$ over the drive detuning and amplitude scale at fixed $\beta$; the search variables, bounds, and iteration counts are listed in Appendix~\ref{app:D}. Only the $\pi/2$ rotation about $X$ is calibrated numerically; other rotation angles follow by scaling the pulse area and other axes by shifting the carrier phase.

\subsection{Optimal DRAG coefficient}\label{sec:beta}

The $|e\rangle\leftrightarrow|f\rangle$ coupling shares the same envelope $\mathcal A(t)$ as $|g\rangle\leftrightarrow|e\rangle$, so the factor $m_{12}/m_{01}$ enters both the leakage and the correction terms and cancels. The analytic optimal coefficient is fixed by the level splitting alone:
\begin{equation}
\beta^*=\frac{1}{2\pi|\tilde\alpha|}=\frac{1}{|\alpha|}.
\label{eq:beta}
\end{equation}
Because $\tilde\alpha$ is quoted in cyclic frequency and time is in ns, $\beta$ has units of ns; for the reference device $\beta^*=0.6628\,\mathrm{ns}$.

Figure~\ref{fig:drag}(a) shows a scan in the three-level rotating-wave model at the baseline $T=15\,\mathrm{ns}$ over $0\le\beta\le1.2\,\mathrm{ns}$; at each $\beta$ the drive detuning and amplitude are calibrated in the full three-level model, including the drive-induced ac-Stark shift. The infidelity has a grid minimum of $2.22\times10^{-8}$ at $\beta=0.660\,\mathrm{ns}$, $0.4\%$ below the analytic value in Eq.~\eqref{eq:beta}, and equals $5.54\times10^{-5}$ at $\beta=0$, a suppression by a factor of about $2.5\times10^{3}$. At $\beta=0.60\,\mathrm{ns}$ and $0.72\,\mathrm{ns}$, about $9\%$ to either side of the analytic optimum, the infidelity is $5.42\times10^{-7}$ and $2.16\times10^{-7}$, both below $10^{-6}$ and far below the no-DRAG value, so the scan minimum is broad enough for experimental tolerance. The five-level verification below uses the analytic $\beta^*$ from Eq.~\eqref{eq:beta}.

\begin{table*}[!t]
\caption{Design rules and operating-point parameters for the reference device. The quiet window is the idle-coherence bias range where $T_\varphi^*>T_1^Z$, and its half-width is the worst-case quasistatic value. $N_\pi=2f_R^Z\min(T_1^Z,T_\varphi^*)$ is the gate-count proxy of Sec.~\ref{sec:gatecount}, and the proxy optima are the asymmetries at which it or its combined-envelope variant peaks. The last column lists the main experimental risk for each rule; the recommended values and gate errors are simulation targets, and the tolerance ranges are operating ranges for calibration.}
\label{tab:design}
\footnotesize
\setlength{\tabcolsep}{3pt}
\begin{tabular}{@{}p{0.14\linewidth}p{0.22\linewidth}p{0.34\linewidth}p{0.24\linewidth}@{}}
\toprule
\rr Quantity & \rr Recommended value or range & \rr Rationale and boundary & \rr Experimental risk or note \\
\midrule
\rr Junction asymmetry $d$ & \rr Baseline $50\%$ (deliberate asymmetry~\cite{strand2013,sete2017,manenti2021,dalton2026}); proxy optima $8.9\%$ and $8.1\%$; contrast $5\%$--$50\%$ & \rr $f_R^Z\propto d$, $T_1^Z\propto1/d^2$; baseline: $T_1^Z=0.368\,\mathrm{ms}$, quiet half-width $6.04\times10^{-4}\,\Phi_0$, $N_\pi=4.81\times10^4$; $d=10\%$: $T_1^Z=9.2\,\mathrm{ms}$; $d=5\%$: no quiet window; $8.9\%$ proxy optimum closes the window & \rr Large $d$ shortens $T_1^Z$ and widens the quiet window; small $d$ slows the gate \\
\rr Resonance and charging parameters & \rr $E_{J\Sigma}/h=15.8\,\mathrm{GHz}$, $C_\Sigma=90.0\,\mathrm{fF}$, $E_C/h=215.22\,\mathrm{MHz}$ & \rr $f_{01}=4.9905\,\mathrm{GHz}$, $\tilde\alpha=-240.1\,\mathrm{MHz}$, $m_{01}=0.3802$ ($6.42\%$ below $\varphi_{\rm zpf}$) & \rr Recalibrate $f_{01}$ and $\tilde\alpha$ after fabrication \\
\rr Sweet-spot bias & \rr Upper sweet spot $\Phi_{\rm ext}=0$, $\varphi_x^0=0$ & \rr First-order flux noise and longitudinal term vanish; exact $V_T=3.00345\,\mathrm{GHz}$ & \rr Bias drift restores first-order flux noise \\
\rr Mutual inductance and power & \rr $M=5\,\mathrm{pH}$, $P_{\rm chip}=-72.9\,\mathrm{dBm}$ & \rr $I_0=2.865\,\mu\mathrm{A}$, $\delta\Phi/\Phi_0=6.93\times10^{-3}$, $f_R^Z=65.36\,\mathrm{MHz}$, $T_1^Z=0.368\,\mathrm{ms}$; larger $M$ lowers current and heating but shortens $T_1^Z\propto1/M^2$ & \rr Heating vs $T_1^Z$; check current density \\
\rr Z-line microwave and dc paths & \rr Gate tone at $f_{01}$ on attenuated microwave arm; dc bias on low-loss arm; bias tee plus diplexer & \rr Microwave arm about $70$ to $73\,\mathrm{dB}$ at the reference tone for a $0\,\mathrm{dBm}$ source and $-160\,\mathrm{dBm/Hz}$ floor, $4.9\,\mathrm{dB}$ more than an XY line; low-pass below $\omega_q$ blocks a same-line tone; Ref.~\cite{dalton2026} uses an on-chip stopband & \rr Combiner loss, mismatch, and parasitic modes \\
\rr Drive frequency and amplitude operating region & \rr $f_d=f_{01}=4.9905\,\mathrm{GHz}$, away from $4.8705\,\mathrm{GHz}$ & \rr Two-photon half/full transfer $3.02/4.28\,\mathrm{MHz}$ in $5\,\mu\mathrm{s}$; raw ge-line leakage $0.13/1.1/3.2\%$ at $d=10/30/50\%$; three-level rotating-wave map near $f_{01}$ & \rr Resonances outside $4.5$ to $5.2\,\mathrm{GHz}$ unchecked \\
\rr Pulse and DRAG & \rr Centered cosine/sine envelope $s(t)=\cos(\pi(t-T/2)/T)$; $T=15\,\mathrm{ns}$, peak $f_R=26.18\,\mathrm{MHz}$ & \rr $A_y=\beta\dot A_x$, $\beta=1/(2\pi|\tilde\alpha|)=0.6628\,\mathrm{ns}$; calibrate detuning and amplitude, then scan $\beta$ & \rr Detuning or amplitude miscalibration degrades DRAG minimum \\
\rr Robustness tolerances & \rr Error $<10^{-4}$ within $\pm0.20\,\mathrm{MHz}$ and $\pm1.25\%$; passband edge $f_c\ge5.2\,\mathrm{GHz}$ ideal, $\ge6\,\mathrm{GHz}$ practical, for direct synthesis & \rr Error $<10^{-3}$ within $\pm0.70\,\mathrm{MHz}$ and $\pm2.5\%$; tracked $1\%$ drift: $E_{J\Sigma}$ gives $3.6\times10^{-5}$, $C_\Sigma$ $2.4$ and $2.7\times10^{-6}$, $d$ $6.2\times10^{-5}$; ideal sharp low-pass: $5.2$ or $6.0\,\mathrm{GHz}$ gives $9.06\times10^{-6}$ or $5.57\times10^{-7}$ & \rr Real rolloff and group-delay ripple increase the error \\
\rr Gate performance, unitary & \rr $T=15\,\mathrm{ns}$ SX: rotating-wave infidelity $5.54\times10^{-5}\to1.57\times10^{-8}$ & \rr Five-level recalibrated: $5.37\times10^{-5}\to1.15\times10^{-7}$, leakage $5.37\times10^{-5}\to1.01\times10^{-7}$; six-level within $0.02\%$ and $T/300000$ within $0.05\%$; peak power $8.0\,\mathrm{dB}$ below reference & \rr Closed-system target \\
\rr Gate performance, Lindblad & \rr $T=15\,\mathrm{ns}$, drive-port relaxation at $T_1^Z=0.368\,\mathrm{ms}$ & \rr Process infidelity $2.04\times10^{-5}$, average gate $1.37\times10^{-5}$, leakage $1.01\times10^{-7}$ & \rr Drive-port relaxation only; the full multilevel operator changes the process infidelity by $0.2\%$ \\
\rr Gate performance, combined & \rr $T=15\,\mathrm{ns}$, all modeled channels & \rr Combined process $2.17\times10^{-5}$, average gate $1.46\times10^{-5}$, leakage $4.56\times10^{-7}$ at $T_\varphi^*=T_{\rm floor}$ and $n_{\rm th}=10^{-2}$; quiet-window edge $4.16\times10^{-5}$; single-channel increments add & \rr Calibrated DRAG, port relaxation, thermal excitation, effective dephasing \\
\bottomrule
\end{tabular}
\end{table*}

\subsection{Gate verification}\label{sec:duration}

\begin{figure*}[!t]
\includegraphics[width=\textwidth]{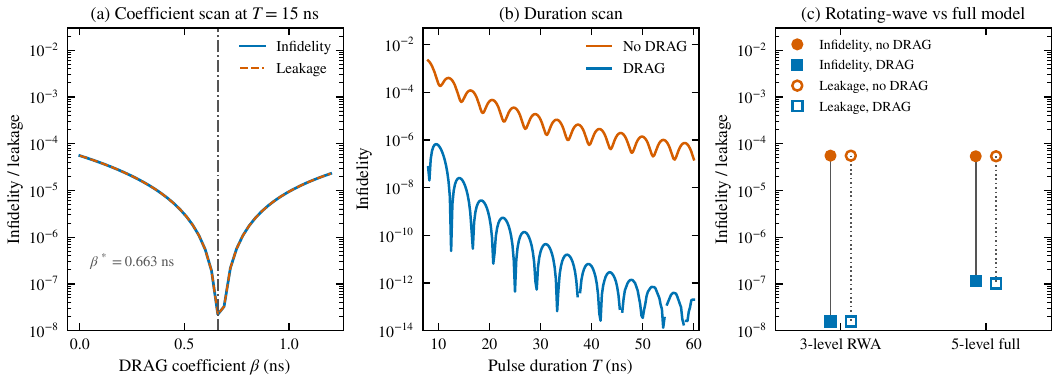}
\caption{DRAG shaping of the sweet-spot flux gate. (a) Calibrated gate infidelity and leakage against the DRAG coefficient $\beta$ at $T=15\,\mathrm{ns}$ in the three-level rotating-wave model; the dash-dotted vertical line marks the analytic optimum $\beta^*=1/(2\pi|\tilde\alpha|)=0.663\,\mathrm{ns}$ from Eq.~\eqref{eq:beta}, and the grid minimum is at $\beta=0.660\,\mathrm{ns}$ with infidelity $2.22\times10^{-8}$, against $5.54\times10^{-5}$ without DRAG. (b) Gate infidelity against pulse duration $T$ without DRAG and with DRAG in the same model, each on a $0.25\,\mathrm{ns}$ grid of durations between 8 and 60 ns; the DRAG curve leaves the axis where the infidelity falls below $10^{-14}$, the numerical floor of the model. (c) Three-level rotating-wave model and five-level lab-frame full model at $T=15\,\mathrm{ns}$ after recalibration in the full model; filled symbols denote infidelity and open symbols denote leakage.}
\label{fig:drag}
\end{figure*}

DRAG lowers the calibrated error at every pulse duration in the three-level rotating-wave model, as shown in Fig.~\ref{fig:drag}(b). At $T=8\,\mathrm{ns}$ the error without DRAG is $2.13\times10^{-3}$, suppressed by DRAG to $7.13\times10^{-8}$; at the baseline $T=15\,\mathrm{ns}$ it drops from $5.54\times10^{-5}$ to $1.57\times10^{-8}$. At $T=40\,\mathrm{ns}$ the DRAG error is $4.97\times10^{-12}$ against $9.29\times10^{-7}$ without DRAG, and at $T=60\,\mathrm{ns}$ it reaches $2.00\times10^{-13}$ against $1.53\times10^{-7}$.

The DRAG curve is not monotonic. The residual leakage oscillates with the anharmonic phase $2\pi|\tilde\alpha|T$ accumulated over the pulse: it is smallest where $|\tilde\alpha|T$ is close to an integer, at $T=12.5$, $16.8$, $20.8$, and $25.0\,\mathrm{ns}$, where $|\tilde\alpha|T=3$, $4$, $5$, and $6$, and at every further integer up to $|\tilde\alpha|T=14$ at $58.3\,\mathrm{ns}$, and largest between these points, for example $5.93\times10^{-7}$ at $10\,\mathrm{ns}$. On a $0.25\,\mathrm{ns}$ grid of durations between 8 and 60 ns the minima fall within $0.04$ cycles of integer $|\tilde\alpha|T$; beyond $35\,\mathrm{ns}$ the infidelity at the minima lies below $10^{-13}$, the floor of the numerical model. Without DRAG the error carries the same phase in antiphase: its leading leakage amplitude is proportional to the Fourier transform of the cosine envelope at the anharmonicity frequency, $\cos(\pi|\tilde\alpha|T)$, which vanishes at the half-integers.

At $T=15\,\mathrm{ns}$ the peak cyclic Rabi frequency is $26.18\,\mathrm{MHz}$; the corresponding peak flux swing is $\delta\varphi_x=0.00870\,\mathrm{rad}$, and the peak power is about $8.0\,\mathrm{dB}$ below the $-72.9\,\mathrm{dBm}$ reference used for the single-tone comparisons.

We next substitute the same pulse into the five-level lab-frame Eq.~\eqref{eq:H5}, which contains the full $\cos\varphi_x$ term and all higher harmonics, and recalibrate the drive detuning and amplitude in the full model. The calibrated drive frequency lands $0.91\,\mathrm{MHz}$ below $f_{01}$, which compensates the ac-Stark shift of the driven transition. At the baseline $T=15\,\mathrm{ns}$, the recalibrated DRAG gate reaches an infidelity of $1.15\times10^{-7}$ and a leakage of $1.01\times10^{-7}$; without DRAG both are $5.37\times10^{-5}$, so DRAG suppresses them by factors of 469 and 531. The residual is leakage-limited: the part that is not leakage is $1.4\times10^{-8}$. The coefficient $\beta$ is fixed at $\beta^*$ in this lab-frame simulation rather than rescanned; it is determined by the static anharmonicity of the exact charge-basis spectrum, which the five-level representation leaves unchanged, and the three-level grid minimum, shifted by the finite pulse edges, lies only $0.4\%$ below $\beta^*$ while the DRAG minimum is broad.

The result is converged in level truncation and time step to the stated precision. The integration uses fourth-order Runge-Kutta with step size $\Delta t=T/100000$ for the detuning and amplitude search and $T/200000$ for the final values; refinement to $T/300000$ changes the infidelity by $0.05\%$, while the leakage stays at $1.01\times10^{-7}$. A six-level truncation gives the same infidelity and leakage within $0.02\%$. Repeating the gate at $n_g=0.5$ with the same calibration gives infidelity $1.15\times10^{-7}$ and leakage $1.01\times10^{-7}$, a change of $0.2\%$. If the rotating-wave calibration point is retained in the full model without retuning the detuning and amplitude, the DRAG infidelity is $1.31\times10^{-6}$, more than eleven times the recalibrated value; retuning in the full model is therefore an essential step of the protocol.

\subsection{Open-system error budget}\label{sec:openbudget}

Drive-port relaxation adds to the unitary error through the Lindblad master equation for the same five-level pulse with the single computational jump operator $\sqrt{\Gamma_1^Z}\,|g\rangle\langle e|$ and $\Gamma_1^Z=1/T_1^Z=2.72\times10^3\,\mathrm{s}^{-1}$. With the recalibrated pulse, the process infidelity $1-F_{\rm pro}$, evaluated over the four operator-basis inputs defined in Sec.~\ref{sec:pulse}, is $2.04\times10^{-5}$, the average gate infidelity is $1.37\times10^{-5}$, and the leakage is $1.01\times10^{-7}$. The relaxation probability over the gate, $p=T/T_1^Z=4.08\times10^{-5}$, sets the scale: to first order amplitude damping adds $p/2\approx2.0\times10^{-5}$ to the process infidelity and $p/3\approx1.4\times10^{-5}$ to the average gate infidelity, in agreement with the simulation. Thermal excitation at a thermal photon occupation $n_{\rm th}=10^{-2}$, the 1\% equilibrium bound of Sec.~\ref{sec:stability}, changes the single-channel process infidelity to $2.09\times10^{-5}$ and the average gate infidelity to $1.39\times10^{-5}$.

To check the jump-operator truncation, we repeat the relaxation and thermal runs with the full positive-frequency components of $P_{\rm trunc}\sin\hat\varphi P_{\rm trunc}$, where $P_{\rm trunc}$ projects onto the retained five levels, normalized to $m_{01}$ and weighted by $\omega_{ij}/\omega_{01}$ with $\omega_{ij}$ the eigenfrequency difference between levels $i$ and $j$; this includes the $|f\rangle\to|e\rangle$ cascade and all higher allowed transitions. It gives a process infidelity of $2.05\times10^{-5}$ and an average gate infidelity of $1.37\times10^{-5}$ with leakage $1.02\times10^{-7}$; with $n_{\rm th}=10^{-2}$ it gives $2.13\times10^{-5}$ and $1.43\times10^{-5}$ with leakage $4.55\times10^{-7}$. The single-channel operator is therefore accurate to $0.2\%$ for relaxation alone and $1.9\%$ with thermal photons, while the full operator raises the thermal leakage from $1.02\times10^{-7}$ to $4.55\times10^{-7}$ through the $|e\rangle\leftrightarrow|f\rangle$ transitions.

For the dephasing estimates, the relevant coherence time defines the exponential pure-dephasing rate $\gamma_\varphi=1/T_\varphi^*$. Sweet-spot dephasing with $T_\varphi^*=T_{\rm floor}=15.19\,\mathrm{ms}$ gives process and average gate infidelities of $2.09\times10^{-5}$ and $1.40\times10^{-5}$; at the quiet-window edge, $T_\varphi^*=T_1^Z$, they rise to $4.08\times10^{-5}$ and $2.72\times10^{-5}$, with leakage $1.27\times10^{-7}$. Within the reference model, drive-port relaxation dominates the error budget and leakage stays more than two orders of magnitude below it.

Static flux offsets outside the quiet window are tested at the gate level with the quasistatic $\gamma_\varphi=1/T_\varphi^*(\Delta\Phi)$. At $\Delta\Phi=10^{-3}\,\Phi_0$, where $T_\varphi^*=0.222\,\mathrm{ms}$, the process infidelity rises from $2.04\times10^{-5}$ to $5.41\times10^{-5}$ and the average gate infidelity to $3.61\times10^{-5}$; at $2\times10^{-3}\,\Phi_0$ they reach $8.78\times10^{-5}$ and $5.86\times10^{-5}$, and at $10^{-2}\,\Phi_0$ $3.57\times10^{-4}$ and $2.38\times10^{-4}$. The $10^{-4}$ process-infidelity boundary therefore lies between $2\times10^{-3}$ and $10^{-2}\,\Phi_0$, several times wider than the idle-coherence half-width of $6.04\times10^{-4}\,\Phi_0$.

To assemble a single operating-point error budget, we run the full-operator Lindblad simulation with drive-port relaxation, thermal excitation at $n_{\rm th}=10^{-2}$, and effective dephasing all active. At the sweet-spot floor $T_\varphi^*=T_{\rm floor}=15.19\,\mathrm{ms}$, the combined process infidelity is $2.17\times10^{-5}$, the average gate infidelity is $1.46\times10^{-5}$, and the leakage is $4.56\times10^{-7}$; at the quiet-window edge $T_\varphi^*=T_1^Z$, the combined process and average gate infidelities are $4.16\times10^{-5}$ and $2.79\times10^{-5}$ with leakage $4.81\times10^{-7}$. The combined result equals the unitary value plus the three single-channel increments to the quoted precision. Material-limited coherence, stochastic noise of the arbitrary waveform generator, and non-Markovian $1/f$ dynamics lie outside this budget.

\subsection{Robustness and waveform requirements}\label{sec:robust}

\begin{figure*}[t]
\includegraphics[width=\textwidth]{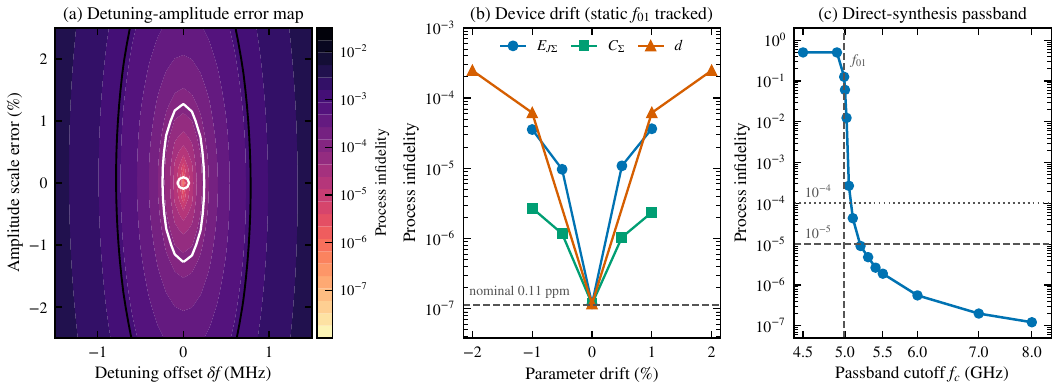}
\caption{Robustness of the sweet-spot flux DRAG gate at $T=15\,\mathrm{ns}$. (a) Five-level process infidelity against detuning offset $\delta f$ and relative amplitude scale error around the recalibrated operating point; contours mark $10^{-4}$ and $10^{-3}$, and the open circle marks zero offset. (b) Process infidelity under drift of $E_{J\Sigma}$, $C_\Sigma$, and $d$ with the static $f_{01}$ tracked and the nominal amplitude calibration fixed; the dashed line is the nominal $1.15\times10^{-7}$. (c) Three-level rotating-wave infidelity when an ideal sharp low-pass with cutoff $f_c$ is applied to the full synthesized drive waveform; the vertical dashed line marks $f_{01}=4.99\,\mathrm{GHz}$, and below it the carrier is blocked while the lower sidebands still pass. Dotted and dashed lines mark $10^{-4}$ and $10^{-5}$.}
\label{fig:robust}
\end{figure*}

The $1.15\times10^{-7}$ point is a calibrated target with finite tolerance. Figure~\ref{fig:robust}(a) maps the five-level process infidelity around the recalibrated operating point; it stays below $10^{-4}$ within $\pm0.20\,\mathrm{MHz}$ detuning offset and $\pm1.25\%$ amplitude scale error along the two axes, and below $10^{-3}$ within $\pm0.70\,\mathrm{MHz}$ and $\pm2.5\%$ over the sampled grid. After the static $f_{01}$ is tracked, a $1\%$ variation of $E_{J\Sigma}$ changes the process infidelity to $3.6\times10^{-5}$, a $1\%$ variation of $C_\Sigma$ gives $2.4\times10^{-6}$ and $2.7\times10^{-6}$ for the two signs, and a $1\%$ variation of $d$ gives $6.2\times10^{-5}$; variations of $\pm2\%$ in $d$ give $2.5\times10^{-4}$. A $1\%$ $E_{J\Sigma}$ change without frequency tracking gives $0.73$, so tracking $f_{01}$ is mandatory.

The passband of the arbitrary waveform generator, the instrument that directly synthesizes the drive waveform at $f_d$, must be compared with the carrier itself. Applying an ideal sharp low-pass with cutoff $f_c$ to the full synthesized waveform in the three-level rotating-wave model gives the process infidelities of Fig.~\ref{fig:robust}(c). When the cutoff lies below the carrier, the pulse is absent and the infidelity approaches the no-drive value of one half for the SX target, $0.5008$ at $4.5\,\mathrm{GHz}$ and $0.5002$ at $4.9\,\mathrm{GHz}$, slightly above one half because the lowest sidebands still pass. Once the cutoff reaches the lower sideband the infidelity falls to $1.26\times10^{-1}$ at $4.99\,\mathrm{GHz}$, $6.05\times10^{-2}$ at $5.0\,\mathrm{GHz}$, $2.70\times10^{-4}$ at $5.05\,\mathrm{GHz}$, $9.06\times10^{-6}$ at $5.2\,\mathrm{GHz}$, $5.57\times10^{-7}$ at $6.0\,\mathrm{GHz}$, $2.00\times10^{-7}$ at $7.0\,\mathrm{GHz}$, and $1.22\times10^{-7}$ at $8.0\,\mathrm{GHz}$.

The passband edge must therefore exceed $f_{01}$ by at least the pulse sideband width: $f_c\ge5.2\,\mathrm{GHz}$ keeps the infidelity below $10^{-5}$ in this ideal sharp-cutoff model, and a practical margin for finite rolloff suggests a passband edge of at least $6\,\mathrm{GHz}$ with flat amplitude and group delay across the sidebands around $f_{01}$. Real instruments have finite-order rolloff and group-delay ripple, which increase the error. If the carrier is instead generated by upconverting a baseband envelope with an in-phase and quadrature mixer, the corresponding requirements are image rejection, local-oscillator leakage, and local-oscillator phase noise. These tolerances are collected in Table~\ref{tab:design}.

\subsection{Calibration protocol and relation to charge DRAG}\label{sec:calibration}

Flux DRAG and charge DRAG share the same structure. The drive operators are both odd, $\hat n$ for charge driving and $\sin\hat\varphi$ for flux driving; the adjacent-level matrix-element ratio enters both the leakage and the quadrature-correction terms and cancels, so the optimal $\beta$ in both cases is set only by the anharmonicity. The matrix-element values differ: for charge driving the exact charge-basis ratio is $n_{12}/n_{01}=1.379$, with $n_{12}$ the matrix element of $\hat n$ between $|e\rangle$ and $|f\rangle$, while for flux driving $r=1.313$, and neither equals the harmonic-oscillator value $\sqrt2$. This changes the absolute leakage through the coefficient in Eq.~\eqref{eq:Pfge} but not the location of the optimal DRAG coefficient. The two channels differ where the port enters: at the baseline couplings the Purcell loss and the thermal-excitation rate of the flux port are $3.11$ times those of the capacitive port.

Experimentally, the flux gate requires writing $A_x(t)\cos(2\pi f_d t)+\beta\dot A_x(t)\sin(2\pi f_d t)$ on the arbitrary waveform generator of the Z line. The detuning and amplitude are calibrated as described in Sec.~\ref{sec:duration}, and the quadrature coefficient starts from $\beta^*$ and is then fine-tuned. Modern generalizations of analytic pulse envelopes are given by Hyyppä et al.~\cite{hyyppa2024}. Counterdiabatic driving, a shortcut to adiabaticity in which the time derivative of the intended path enters the drive~\cite{an2016,yin2022}, is a control-theory route to quadrature terms of the same derivative form.

\section{Design rules and experimental protocol}\label{sec:rules}

The numbers so far reduce to three practical questions: which parameters to choose, how stable the bias must be, and how much microwave attenuation the Z line needs. Throughout this section, process infidelity denotes $1-F_{\rm pro}$ of the full gate map, average gate infidelity denotes $1-F_{\rm avg}$, and leakage $L$ is the final population outside $\{|g\rangle,|e\rangle\}$. Table~\ref{tab:design} and a calibration protocol answer the three questions.

\subsection{Parameter and operating-point rules}\label{sec:params}

Table~\ref{tab:design} summarizes the operating point and design ranges. The baseline device uses $E_{J\Sigma}/h=15.8\,\mathrm{GHz}$, $C_\Sigma=90.0\,\mathrm{fF}$, and deliberate asymmetry $d=50\%$; the gate operates at the upper sweet spot $\Phi_{\rm ext}=0$, with $f_d=f_{01}=4.9905\,\mathrm{GHz}$, $M=5\,\mathrm{pH}$, and incident power $P_{\rm chip}=-72.9\,\mathrm{dBm}$. The asymmetry $d$ sets the speed-lifetime trade-off, with the coherence-budget proxy optimum near $9\%$ and the larger baseline chosen for a wide quiet window; the bias stability, microwave attenuation, and calibration tolerances that accompany this choice are quantified in the following subsections.

\subsection{Bias stability and thermal-noise constraints}\label{sec:stability}

\subsubsection{Flux-bias stability requirement}

The finite quiet window is the first engineering constraint, and its quasistatic half-width is a worst-case bound. From Eq.~\eqref{eq:Tphi}, a quasistatic flux bias error $\Delta\Phi$ suppresses $T_\varphi^*$ as $1/\Delta\Phi$ below the floor; for the baseline $d=50\%$, bias errors of $10^{-5}$, $10^{-4}$, $10^{-3}$, and $10^{-2}\,\Phi_0$ give $T_\varphi^*=22.2$, $2.22$, $0.222$, and $0.0222\,\mathrm{ms}$ without the second-order cap. The idle coherence stays at the $T_1^Z$ scale only for a bias stable at the $6\times10^{-4}\,\Phi_0$ level, which calls for slow drift calibration or dc bias stabilization. The gate itself is far more tolerant: with the effective Markovian dephasing of Sec.~\ref{sec:openbudget}, an offset of $10^{-3}\,\Phi_0$ gives a process infidelity of $5.41\times10^{-5}$, an offset of $2\times10^{-3}\,\Phi_0$ gives $8.78\times10^{-5}$, and the $10^{-4}$ boundary lies between $2\times10^{-3}$ and $10^{-2}\,\Phi_0$. A $15\,\mathrm{ns}$ gate is insensitive to high-frequency flux fluctuations, so fast feedback is not what the scheme needs. This flux-bias stability is shared by any gate on a flux-tunable transmon at the same bias; what the single-line Z gate adds is the microwave arm and diplexer on the Z line.

\subsubsection{Thermal-photon and microwave-attenuation budget}

Microwave attenuation and thermal photons on the Z line form the second constraint. The gate tone sits at $\omega_q/2\pi\approx4.99\,\mathrm{GHz}$, and the Z line must deliver this microwave to the SQUID; a low-pass below $\omega_q$ attenuates the gate tone together with the noise; Dalton et al.~\cite{dalton2026} instead pass the tone through the stopband of their on-chip filter. The thermal-photon and Purcell budgets must therefore be set with microwave attenuation on the same footing as the XY line, while the dc bias current uses a weakly attenuated arm to avoid excessive Joule heating.

As a lower bound, counting only the $4\,\mathrm{K}$ thermal source gives a Bose-Einstein occupation $n_B(4\,\mathrm{K},f_{01})=16.2$; after $A\,\mathrm{dB}$ of attenuation the on-chip thermal photon occupancy is $n_{\rm chip}=16.2\times10^{-A/10}$, so suppressing it to $10^{-3}$, $10^{-4}$, or $10^{-5}$ requires $A\approx42.1$, $52.1$, or $62.1\,\mathrm{dB}$, and 60 or 70 dB gives $1.6\times10^{-5}$ or $1.6\times10^{-6}$. Higher-temperature stages and the active noise floor add according to the standard attenuation chain.

The usable attenuation window follows from two conditions. With a $0\,\mathrm{dBm}$ room-temperature source whose noise floor is $-160\,\mathrm{dBm/Hz}$, keeping the equilibrium excited-state fraction $P_e^{\rm eq}=n_{\rm chip}/(1+2n_{\rm chip})$ at $1\%$ requires $A\ge64.7\,\mathrm{dB}$, while delivering the $-72.9\,\mathrm{dBm}$ reference power caps the total attenuation at $72.9\,\mathrm{dB}$; the usable microwave window in this reference example is therefore $65$ to $73\,\mathrm{dB}$ for a capacitive tone, conditional on the stated source power and noise floor.

The flux arm needs $4.9\,\mathrm{dB}$ more. At the baseline couplings the flux channel has $\Gamma_1^Z=2.72\times10^3\,\mathrm{s}^{-1}$, or $T_1^Z=0.368\,\mathrm{ms}$, $3.11$ times the capacitive rate $\Gamma_1^{\rm XY}=874\,\mathrm{s}^{-1}$ with $T_1^{\rm XY}=1.145\,\mathrm{ms}$, so at equal photon occupancy its thermal excitation rate is $3.11$ times larger. Its attenuation floor therefore rises to about $70\,\mathrm{dB}$, which leaves a $3\,\mathrm{dB}$ window below the $72.9\,\mathrm{dB}$ ceiling at the reference tone; the $15\,\mathrm{ns}$ gate needs $8.0\,\mathrm{dB}$ less peak power, which widens the window by the same amount. If the capacitive and inductive couplings share one on-chip port, the two relaxation rates add and the Purcell-limited lifetime becomes $T_1=0.278\,\mathrm{ms}$.

A practical hookup brings the dc bias and the microwave tone together on one on-chip line through a diplexer, either at room temperature~\cite{dalton2026} or at the mixing-chamber plate~\cite{manenti2021}. Appendix~\ref{app:F} works out the wiring budget. The three layouts differ in on-chip port count, low-temperature coax count, dc attenuation, thermal load, and crosstalk; a single coax cannot carry both the full-range dc bias and the $65$ to $73\,\mathrm{dB}$ microwave attenuation at the baseline mutual inductance of $M=5\,\mathrm{pH}$; and a Z line shared between qubits adds a transverse crosstalk that scales with the parasitic mutual inductance.

\subsection{Experimental calibration protocol}\label{sec:flow}

\begin{enumerate}
\item \textbf{Two devices and the sweet spot.} Fabricate a symmetric control device with residual asymmetry below the null-test bound derived in Sec.~\ref{sec:signatures} and asymmetric targets with $d\approx0.1$, $0.3$, and $0.5$, using the same layout except for the junction-area ratio; sweep $\Phi_{\rm ext}$ on each to measure $f_{01}(\Phi_{\rm ext})$, fit $d$ with $f_{01}=f_{\max}[\cos^2(\pi\Phi_{\rm ext}/\Phi_0)+d^2\sin^2(\pi\Phi_{\rm ext}/\Phi_0)]^{1/4}$, and confirm and lock the upper sweet spot $\Phi_{\rm ext}=0$. The symmetric control is the null test for the parity selection rule.
\item \textbf{Measure $V_T$ and the bias curve.} With the XY line muted, apply a flux tone at $f_{01}$ at the sweet spot and fit the slope of $f_R^Z$ against the flux swing $\delta\Phi$ from $P_e(t)$; repeat at other bias points to test whether $V_T(\varphi_x^0)$ has a minimum at the sweet spot; measure the slope across the $d$ series and for two values of $M$ to verify the scaling $f_R^Z\propto d$ and $f_R^Z\propto M$; on the symmetric control place an upper bound on the residual Rabi response. This test distinguishes the exact model here from the leading-order $\cos\varphi_x$ envelope of Eq.~\eqref{eq:VTlead}.
\item \textbf{Calibrate detuning and amplitude.} Determine $f_d$ and the pulse amplitude by Rabi calibration or with the full model so that the error without DRAG is minimized; this step is essential, because otherwise the DRAG infidelity in Sec.~\ref{sec:duration} rises from $1.15\times10^{-7}$ to $1.31\times10^{-6}$. If the waveform generator synthesizes the carrier at $f_{01}$ directly, keep its passband edge and that of the line above the carrier and its sidebands: $f_c=5.2\,\mathrm{GHz}$ gives $9.06\times10^{-6}$ and $f_c=6\,\mathrm{GHz}$ gives $5.57\times10^{-7}$ in the ideal sharp-cutoff model, so use $f_c\ge6\,\mathrm{GHz}$ with rolloff margin.
\item \textbf{Scan $\beta$ for DRAG.} With the pulse fixed, scan the quadrature coefficient $\beta$; the leakage and gate error should reach a minimum near $\beta\approx1/(2\pi|\tilde\alpha|)$, which can be confirmed by randomized benchmarking, the standard average-gate-error estimate, or by its leakage variant, and compared with the leakage floor of $1.01\times10^{-7}$.
\item \textbf{Stay in the operating region.} Pin the drive frequency at $f_{01}$ and keep the amplitude below the two-photon transfer regime; evaluate the resonant coupling $g_{\rm eff}$ and detuning for the chosen gate duration. The half- and full-transfer amplitudes $3.02$ and $4.28\,\mathrm{MHz}$ refer to a $5\,\mu\mathrm{s}$ observation window; for the present gate the requirement is to stay far from the two-photon line at $4.8705\,\mathrm{GHz}$ and to monitor $|f\rangle$ leakage at the multiphoton lines.
\end{enumerate}

\subsection{Proposed experimental signatures and benchmarks}\label{sec:signatures}

Several measurements test the mechanism. The first establishes that the Rabi oscillations are driven by flux coupling. On devices with $d\approx0.1$, $0.3$, and $0.5$, mute the XY line, filter the Z line to sufficiently low noise at $f_{01}$, and measure the Rabi rate with a flux tone at $f_{01}$. The flux-coupled rate scales as $f_R^Z\propto M$ and $f_R^Z\propto d$, while a stray capacitive rate is independent of $M$; measuring the slope of the rate against the mutual inductance, on two line geometries, and against $d$ therefore isolates the inductive channel. At the reference power the baseline rate is $f_R^Z=65.36\,\mathrm{MHz}$ at $d=50\%$, and the same series tests $T_1^Z\propto1/d^2$ with a baseline $T_1^Z=0.368\,\mathrm{ms}$ at the reference port.

The second is the null test of the selection rule on a symmetric control. At the upper sweet spot the null is exact for any offset charge, because the even term of Eq.~\eqref{eq:dH} carries the factor $\sin\varphi_x^0$ and vanishes there as an operator; across the bias range of Fig.~\ref{fig:selection}(b), the predicted response of an exactly symmetric device is below $9.7\times10^{-15}\,\mathrm{GHz}$ at $n_g=0$ and $0.5$. A control with residual asymmetry $d$ shows the rate $f_R\propto d$, about $1.3\,\mathrm{MHz}$ at $d=1\%$ at the reference power, so a $1\%$ control is not a null test if the Rabi resolution $f_R^{\rm th}$ is below this value. The quantitative null-test condition is $d<d_0 f_R^{\rm th}/f_R(d_0)$, where $d_0$ is the asymmetry of a reference device and $f_R(d_0)$ its rate at the same power; for example, $f_R^{\rm th}=0.1\,\mathrm{MHz}$ requires $d<7.7\times10^{-4}$, a demanding requirement on junction-area control. The $d$ series and the $M$ scaling are therefore the practical tests of the selection rule, and offset charge matters only for the bias scan, where the residual $|\langle g|\cos\hat\varphi|e\rangle|$ reaches $8.8\times10^{-3}$ at $n_g=0.25$ and $\varphi_x^0=0.45\pi$.

The third measurement separates the exact matrix element from the leading-order envelope. The full model predicts that $f_R^Z$ rises with static bias away from the sweet spot, because $V_T(\varphi_x^0)$ has a local minimum there, by $4.6\%$ at $\varphi_x^0=0.1\pi$ and $19.9\%$ at $0.2\pi$; the leading-order envelope of Eq.~\eqref{eq:VTlead} predicts a monotonic decrease. Observing the rise requires systematic control at the few-percent level. Residual stray capacitance on the Z line adds a capacitive Rabi signal that also varies with flux bias and can mask or invert the minimum, which the $M$ scaling separates. Spatial inhomogeneity of the junction-area ratio makes the effective $d$ bias dependent, junction-capacitance asymmetry shifts the rate by about $4.4\%$ at the conservative benchmark of Appendix~\ref{app:A} and must be bounded or calibrated, and finite offset charge adds the $n_g$-dependent residual. If the local minimum is not resolved, these contributions may dominate, which constrains the device rather than falsifying the parity mechanism.

The fourth tests the operator structure of the channel with a DRAG scan. Scanning $\beta$ on a $15\,\mathrm{ns}$ gate should give a leakage minimum at $\beta^*=1/(2\pi|\tilde\alpha|)=0.6628\,\mathrm{ns}$, the value predicted by the charge-DRAG structure, with a suppression by a factor of about 470 for the baseline device and a leakage floor near $1.01\times10^{-7}$ in the closed-system model. Randomized benchmarking and leakage randomized benchmarking can test whether the measured minimum coincides with the charge-DRAG optimum.

The fifth maps the quiet window with a bias scan of the idle coherence. Measuring $T_\varphi^*$ against static flux offset should give half-widths of $6.04\times10^{-4}\,\Phi_0$ at $d=50\%$, $1.79\times10^{-4}\,\Phi_0$ at $d=30\%$, and $1.83\times10^{-5}\,\Phi_0$ at $d=10\%$, with $T_\varphi^*$ falling as $1/\Delta\Phi$ outside. Sweeping the amplitude near $f_{02}/2$ should additionally reveal the two-photon half-transfer amplitude of $3.02\,\mathrm{MHz}$ in a $5\,\mu\mathrm{s}$ window.

\section{Relation to existing work}\label{sec:boundary}

Resonant flux driving of flux qubits is established. Chiorescu et al.~\cite{chiorescu2004} and Plourde et al.~\cite{plourde2005} measured flux-driven Rabi oscillations, and Yoshihara et al.~\cite{yoshihara2006} showed that operation at an optimal bias minimizes $1/f$ flux-noise dephasing. In fluxonium the flux modulation is transverse by selection rule at the half-flux sweet spot~\cite{zhang2021,weiss2022}, and a Purcell-protected flux line with subharmonic drives has given full control of a fluxonium through a single filtered channel~\cite{schirk2025}. These platforms need no asymmetry. The transmon is the opposite case: its flux enters through the even operator $\cos\hat\varphi$, so the weak-drive channel at the upper sweet spot is closed by parity and opened only by junction asymmetry.

The transverse term itself dates to the paper that introduced the transmon. Koch et al.~\cite{koch2007} wrote the split-transmon Hamiltonian as a cosine well of depth $E_{J\Sigma}R$ whose minimum sits at $\theta_{\rm w}$, remarked that the flux dependence of $\theta_{\rm w}$ may allow additional qubit control by ac magnetic fields, and estimated, in their section on relaxation due to flux coupling, the flux-line relaxation of the asymmetric transmon from the operator of Eq.~\eqref{eq:dH}; for $d=10\%$ they found the longest $T_1$ at an integer flux, which means the smallest matrix element there. The closed form of the drive matrix element, its curvature, and the gate it performs are the subject of the present work.

Flux modulation of asymmetric transmons has since followed the route of longitudinal frequency modulation. Beaudoin et al.~\cite{beaudoin2012} proposed first-order sidebands by modulating the qubit frequency through the flux line, Strand et al.~\cite{strand2013} realized them in a device with $d\approx0.49$, and Ware's thesis~\cite{ware2015} summarized the Jaynes-Cummings and Bessel-function treatment of these sidebands. Didier et al.~\cite{didier2018} developed a perturbation theory for parametrically modulated transmons, noted that odd harmonics vanish at the sweet spots, and derived nonadiabatic driving terms in the effective Hamiltonian while focusing on frequency modulation and parametric gates. Their effective Hamiltonian also contains single-qubit drive lines at odd harmonics of the modulation frequency, which their rotating-wave approximation drops in favor of the entangling gates.

The coefficient of these lines reflects the single-sided flux assignment of their Hamiltonian, in which the induced term $-\hbar\dot\varphi_x\hat n$ is absent: at the sweet spot it equals $E_{J1}/E_{J\Sigma}$, which does not vanish for a symmetric SQUID. Restoring the induced term, shown to be mandatory by You et al.~\cite{you2019} and verified by Bryon et al.~\cite{bryon2023}, reduces the coefficient to the $dE_{J\Sigma}$ of Eq.~\eqref{eq:VT} here. In frequency units, the identity $dE_{J\Sigma}m_{01}=df_{01}n_{01}$ follows exactly from the commutator relation $[H,\hat n]=iE_{J\Sigma}\sin\hat\varphi$ at the sweet spot for the sinusoidal Josephson potential of Eq.~\eqref{eq:H} and holds to machine precision in the present charge basis; it is not a harmonic-oscillator approximation.

The resonant transverse channel at $f_d=f_{01}$ becomes a single-qubit gate operating point here, in the weak-drive regime at the sweet spot. In the strong-drive regime, Deve et al.~\cite{deve2026} express the flux-modulated Josephson Hamiltonian of an asymmetric SQUID as a Bessel series in Appendix B of their paper. For small ac amplitude its first-harmonic term $-2dE_{J\Sigma}J_1(\theta_{\rm ac})\cos\theta_{\rm dc}\sin\hat\varphi\cos\omega_dt$, with $J_1$ the first-order Bessel function and $\theta_{\rm ac}$, $\theta_{\rm dc}$ the reduced ac and dc flux amplitudes, has the same coefficient as Eq.~\eqref{eq:dH} here, and they note that a finite asymmetry breaks the transmon parity selection rule. Deve et al. study collapse and inversion of the potential under strong driving, where this term adds to the spurious multi-excitation processes that may hinder observation of the collapse point. The present gate operates in the weak-drive regime $\delta\varphi_x\le0.031\,\mathrm{rad}$, where this term is the gate drive.

Single-line control has followed several approaches. Manenti et al.~\cite{manenti2021} packed microwave and flux onto one chip port and placed the capacitive and inductive couplings on an equal footing; Dalton et al.~\cite{dalton2026} combined microwave and low-frequency flux onto one on-chip low-pass filter line, with the microwave drive coupled through the stopband both inductively through the SQUID and capacitively through the qubit island, and demonstrated $48\,\mathrm{ns}$ DRAG gates at the lower flux-insensitive point; Gul\'{a}csi and Burkard~\cite{gulacsi2026} showed theoretically that time-dependent flux on a capacitively coupled tunable coupler induces a cross-voltage drive that enables single-qubit gates through the coupler flux line.

Table~\ref{tab:comparison} collects the single-line comparison across evidence type, sweet-spot position, drive channel, ports and wiring, lifetime and quiet window, and gate result. The present scheme makes the upper sweet spot the gate operating point and calibrates the $d$-induced $\sin\hat\varphi$ transverse channel of the asymmetric SQUID, with exact matrix elements, coherence budget, multilevel phase diagram, and DRAG shaping; its reported gate error is a numerical simulation target, whereas the experimental comparisons report errors from randomized benchmarking, or RB. It differs from Ref.~\cite{manenti2021} by using the $d$-induced inductive channel without a capacitive port, from Ref.~\cite{dalton2026} by operating at the upper sweet spot without an on-chip filter stopband, and from Ref.~\cite{gulacsi2026} by needing no second device and no capacitive coupling.

\begin{table*}[!t]
\caption{Comparison of single-line control approaches. Evidence marks experiment, theory, or simulation; on-chip filter denotes an on-chip stopband filter used to separate the microwave drive from the dc bias; coaxes counts low-temperature coaxial lines to the mixing chamber; not reported marks quantities absent from the cited work. $T_1$ is the relaxation lifetime, port-limited in this work and measured in the experiments, and the quiet window is the idle-coherence bias range where $T_\varphi^*>T_1^Z$, whose half-width $\Delta\Phi$ is given.}
\label{tab:comparison}
\footnotesize
\setlength{\tabcolsep}{3pt}
\begin{tabular}{@{}p{0.12\linewidth}p{0.21\linewidth}p{0.19\linewidth}p{0.19\linewidth}p{0.21\linewidth}@{}}
\toprule
\rr Scheme and evidence & \rr Sweet spot and transverse channel & \rr Ports, filter, and coaxes & \rr $T_1$ / quiet window & \rr Gate result and main error \\
\midrule
\rr Manenti et al.~\cite{manenti2021}, experiment & \rr Shared on-chip line; capacitive and inductive mixture on one port & \rr No filter; one on-chip port; 2 coaxes, combined at the mixing chamber & \rr Measured $T_1$ averaging $75\,\mu\mathrm{s}$, below the design Purcell limit of $200\,\mu\mathrm{s}$; quiet window not reported & \rr $100\,\mathrm{ns}$ DRAG; RB fidelity above $99.5\%$, from $99.93\%$ to $98.09\%$ per qubit; rotation retains the capacitive channel \\
\rr Dalton et al.~\cite{dalton2026}, experiment & \rr Lower sweet spot; well displacement, the $\cos\hat\varphi$ term, with mixed inductive and capacitive drive that the experiment does not separate & \rr On-chip low-pass filter; one on-chip port; 1 coax & \rr Measured $T_1=46.3\,\mu\mathrm{s}$ at the RB point; quiet window not reported & \rr $48\,\mathrm{ns}$ DRAG; measured average gate error $6.0(4)\times10^{-4}$, of which decoherence accounts for $4.4\times10^{-4}$ \\
\rr Gul\'{a}csi and Burkard~\cite{gulacsi2026}, theory & \rr Coupler-driven; cross-voltage drive through a capacitively coupled tunable coupler & \rr No filter; extra coupler; coaxes not specified & \rr Not characterized & \rr Simulated coupler-driven X gate; average gate fidelity and leakage reported versus gate time, limited by leakage; requires a second device \\
\rr This work, simulation & \rr Upper sweet spot; $d$-induced $\sin\hat\varphi$ inductive drive & \rr No on-chip filter; off-chip diplexer; saves the on-chip capacitive port; 2 cryogenic coaxes, or 1 for small offsets only & \rr Port-limited $T_1^Z=0.368\,\mathrm{ms}$; quiet half-width $6.04\times10^{-4}\,\Phi_0$ at $d=50\%$ & \rr $15\,\mathrm{ns}$ SX DRAG; unitary $1.15\times10^{-7}$, with port relaxation $2.04\times10^{-5}$ \\
\bottomrule
\end{tabular}
\end{table*}

The lower sweet spot used in Ref.~\cite{dalton2026} differs in mechanism from the present scheme. There the transverse matrix element comes from well displacement, the $\cos\hat\varphi$ term of Sec.~\ref{sec:selection}, together with a capacitive contribution that the experiment does not separate from it; the present gate uses the $d$-induced $\sin\hat\varphi$ channel at the upper sweet spot. The two sweet spots are complementary rather than ranked. By the speed-to-loss relation of Eq.~\eqref{eq:universal} the squared rate times the lifetime equals $4P_{\rm chip}/(\hbar\omega_q)$ at both spots and is therefore larger at the lower spot by the ratio of the transition frequencies, $1.44$. The lower spot drives $2.3$ times faster at the same swing, and the upper spot suits a qubit parked at zero flux, with a channel that the asymmetry controls and that closes as $d\to0$.

Related sweet-spot engineering includes the fluxonium-type flatsonium of Sete et al.~\cite{sete2017} and the flux-activated bosonic memory of Valadares et al.~\cite{valadares2026}. The former engineers the sweet spots and flat transition spectrum but does not calibrate the resonant transverse channel; the latter realizes resonant exchange with an intracavity bosonic mode, not single-qubit flips of the qubit itself. Liu et al.~\cite{liu2025} measured microwave-driven Rabi oscillations above $100\,\mathrm{MHz}$ at the half-flux sweet spot of a strongly anharmonic InAs-Al transmon; that is capacitive driving, and the lower sweet-spot discussion in Sec.~\ref{sec:selection} gives the flux-driven symmetry counterpart. Time-dependent flux quantization and flux assignment were developed by You, Sauls, and Koch~\cite{you2019}; Bryon et al.~\cite{bryon2023} verified experimentally that the induced flux term cannot be omitted, and Lu et al.~\cite{lu2026} extended the construction to microwave-driven circuits with arbitrary geometry. The two flux assignments of Appendix~\ref{app:A} follow this line.

\section{Benefits, costs, and limitations}\label{sec:limits}

At equal incident power on ideal reflecting ports, the flux gate ties a capacitive gate in speed-to-loss, as shown in Sec.~\ref{sec:universal}. The benefit of the sweet-spot flux gate is the reuse of the Z-line port, so the chip needs no capacitive drive port. The costs follow from making the Z line a broadband microwave port, which a conventional low-pass-filtered Z line is not. The line needs about $70\,\mathrm{dB}$ of microwave attenuation, about $4.9\,\mathrm{dB}$ more than an XY line for the same thermal excitation; a diplexer to combine the gate tone with the dc bias; and a flux bias stable to about $6\times10^{-4}\,\Phi_0$ for the full idle coherence, while the gate itself tolerates offsets between $2\times10^{-3}$ and $10^{-2}\,\Phi_0$. Because the port is broadband, it also limits the lifetime to $T_1^Z=0.368\,\mathrm{ms}$ at the reference coupling, whereas a filtered Z line contributes no Purcell loss.

Three boundaries apply to the numbers. All simulations assume that the Z line couples to the SQUID purely inductively; a stray capacitance to the island opens the conventional capacitive drive, and isolating the inductive channel for the symmetry test requires $C_{\rm str}\lesssim0.71\,\mathrm{aF}$ in the open-port worst case, a bound that the $5.1\,\mathrm{fF}$ of the single-line device of Ref.~\cite{dalton2026} exceeds by four orders of magnitude, so in a real device the symmetry test rests on the $M$ scaling. The dephasing estimates use an effective Markovian rate $\gamma_\varphi=1/T_\varphi^*$ as a design baseline; real $1/f$ noise gives non-exponential, sequence-dependent decay. Material loss, instrument noise, and the full cryogenic chain lie outside the model, and when material loss dominates the port relaxation the coherence-budget proxy grows with $d$ and its optimum near $d\approx9\%$ disappears in favor of the largest useful asymmetry.

\section{Conclusions and outlook}\label{sec:conclusion}

The flux-bias line of a transmon with a deliberately asymmetric SQUID drives Rabi oscillations at the upper sweet spot. Junction asymmetry opens a transverse channel that charge parity closes in a symmetric loop; at the sweet spot itself the selection rule holds for any offset charge. The transverse matrix element has a closed form, the depth of the potential well times the rate at which the asymmetry displaces its minimum, and it is smallest at the sweet spot: it exceeds its sweet-spot value by $4.6\%$ at $0.1\pi$ and $19.9\%$ at $0.2\pi$, opposite to the leading-order envelope. A five-level simulation beyond the rotating-wave approximation confirms the rate formula to within $0.6\%$ at gate-scale swings, and a symmetric device stays at numerical zero. The lower sweet spot opens a second, complementary channel through the displacement of the potential well, $2.3$ times faster at the same swing, with a port-limited lifetime $3.7$ times shorter.

Shaped with a derivative quadrature, the channel gives a $15\,\mathrm{ns}$ gate with unitary infidelity $1.15\times10^{-7}$ and leakage $1.01\times10^{-7}$ in the five-level model. Relaxation through the drive port raises the process infidelity to $2.04\times10^{-5}$ and the average gate infidelity to $1.37\times10^{-5}$. The infidelity stays below $10^{-4}$ for detuning errors within $\pm0.20\,\mathrm{MHz}$ and amplitude errors within $\pm1.25\%$.

The gate reuses the flux line that every flux-tunable transmon already carries, so the chip needs no capacitive drive port. The line then carries an attenuated microwave signal beside the dc bias, and for ideal reflecting drive ports the flux gate shares the speed-to-loss relation of a capacitive gate at equal incident power while needing $4.9\,\mathrm{dB}$ more attenuation for the same thermal excitation. Bias stability, microwave attenuation, and a purely inductive Z line translate into the design rules of Table~\ref{tab:design} and the calibration protocol of Sec.~\ref{sec:flow}.

Several measurements test the mechanism: the scalings of the Rabi rate with mutual inductance and with junction asymmetry, a bias scan in which the rate rises away from the sweet spot, and a leakage minimum at the DRAG coefficient shared with charge driving. Because the same transverse operator also couples the first and second excited states, the flux line that drives single-qubit gates is a natural handle for the parametric two-qubit gates that flux modulation already provides.

\begin{acknowledgments}
This work was supported by the National Natural Science Foundation of China under Grant No.~12674609, by the Guangdong Provincial Key Laboratory of Computility Microelectronics under Grant No.~2024B1212010007, and by the Characteristic Innovation Project of the Guangdong Provincial Department of Education under Grant No.~2026KTSCX106.
\end{acknowledgments}

\section*{Author Contributions}

The authors conceived and performed the work and wrote the manuscript.

\section*{Data Availability Statement}

The Julia simulation scripts and the raw numerical output that support the findings of this article are openly available in the Zenodo repository at \url{https://doi.org/10.5281/zenodo.25379871}. All physical parameters and numerical procedures are documented in Appendix~\ref{app:D}.

\section*{Conflicts of Interest}

The authors declare no conflict of interest.

\section*{AI Use Disclosure}

The authors used DeepSeek-V4.1-Flash for language editing of the manuscript. The authors verified all results and take full responsibility for the work.

\appendix

\section{Derivation of the two flux assignments and gauge equivalence}\label{app:A}

With $\varphi_1=\varphi-\varphi_x$ and $\varphi_2=\varphi+\varphi_x$, the shunt capacitance sees the node phase $\varphi$ while the two junction capacitances see $\varphi\mp\varphi_x$. For $C_{J1}=C_{J2}$ the cross terms cancel, leaving the kinetic energy $\tfrac12(C_s+C_{J1}+C_{J2})\dot\varphi^2$ plus a $\varphi$-independent term in $\dot\varphi_x$. The potential energy is $U=-E_{J1}\cos(\varphi-\varphi_x)-E_{J2}\cos(\varphi+\varphi_x)=-E_{J\Sigma}\cos\varphi_x\cos\varphi-dE_{J\Sigma}\sin\varphi_x\sin\varphi$; after canonical quantization this gives Eqs.~\eqref{eq:U} and~\eqref{eq:H}.

For the single-sided assignment with $C_{J1}=C_{J2}=C_J$, take $\varphi_1=\psi$ and $\varphi_2=\psi+2\varphi_x$, so that the island phase relative to ground is $\psi+\varphi_x$. The shunt capacitance sees the island phase $\psi+\varphi_x$, the first junction sees $\psi$, and the second junction sees $\psi+2\varphi_x$; combining the squared voltages gives
\begin{equation}
T=\frac12 C_\Sigma\dot\psi^2+C_\Sigma\dot\psi\dot\varphi_x+\text{term in }\dot\varphi_x^2,
\end{equation}
where the cross term carries the full capacitance $C_\Sigma=C_s+2C_J$. The conjugate momentum to $\psi$ is therefore $p_\psi=C_\Sigma(\Phi_0/2\pi)^2(\dot\psi+\dot\varphi_x)$. The Legendre transformation gives the single-sided Hamiltonian
\begin{equation}
H_B(t)=4E_C\hat n^2+U_B(\hat\psi,\varphi_x)-\hbar\dot\varphi_x\hat n .
\label{eq:HB}
\end{equation}

The exact relation between the two assignments is
\begin{equation}
\begin{aligned}
H_B(t)&=\mathcal U(t)H(t)\mathcal U^\dagger(t)+i\hbar\dot{\mathcal U}(t)\mathcal U^\dagger(t),\\
\mathcal U(t)&=e^{+i\varphi_x(t)\hat n},
\end{aligned}
\label{eq:gauge}
\end{equation}
where $i\hbar\dot{\mathcal U}\mathcal U^\dagger=-\hbar\dot\varphi_x\hat n$ is exactly the induced term in Eq.~\eqref{eq:HB}. When the offset charge is included, $e^{\pm i\varphi_x\hat n}$ is replaced by the corresponding phase acting on $\hat n-n_g$. A naive single-sided assignment that drops $-\hbar\dot\varphi_x\hat n$ yields gauge-dependent matrix elements with errors that grow with the flux sweep rate.

The numerical check uses $d=0.50$, $\varphi_x(t)=0.15\sin(2\pi\times0.2\,\mathrm{GHz}\times t)$, $T=1\,\mathrm{ns}$, $\Delta t=2\times10^{-4}\,\mathrm{ns}$, and 17 charge states. The maximum static spectral difference between the two assignments is $1.8\times10^{-13}\,\mathrm{GHz}$. For the time-dependent evolution, after mapping the symmetric-assignment evolution to the single-sided one by $\mathcal U(T)$, the error with the induced term is $4.4\times10^{-8}$, while the error without it is $0.0477$. Equation~\eqref{eq:gauge} is thereby fixed in sign and coefficient.

The closed form of Eq.~\eqref{eq:VTwell} rests on the same kind of phase shift. At zero offset charge write the static potential of Eq.~\eqref{eq:U} as $-E_{J\Sigma}R\cos(\hat\varphi-\theta_{\rm w})$, where $R\cos\theta_{\rm w}=\cos\varphi_x^0$ and $R\sin\theta_{\rm w}=d\sin\varphi_x^0$~\cite{koch2007,blais2021}. The unitary $e^{i\theta_{\rm w}\hat n}$ shifts the phase operator to $\hat\varphi+\theta_{\rm w}$ and commutes with $\hat n^2$, so it maps the static Hamiltonian onto $H_R=4E_C\hat n^2-E_{J\Sigma}R\cos\hat\varphi$, and the eigenstates of $H$ are $e^{-i\theta_{\rm w}\hat n}$ times the eigenstates $|g_R\rangle$ and $|e_R\rangle$ of $H_R$.

Conjugating the flux derivative of Eq.~\eqref{eq:dH} by the same unitary and using $\sin\varphi_x^0=(R/d)\sin\theta_{\rm w}$, $\cos\varphi_x^0=R\cos\theta_{\rm w}$, and $\sin^2\theta_{\rm w}+d^2\cos^2\theta_{\rm w}=d^2/R^2$ gives
\begin{equation}
\begin{aligned}
&e^{i\theta_{\rm w}\hat n}\,\frac{1}{E_{J\Sigma}}\frac{\partial H}{\partial\varphi_x}\,e^{-i\theta_{\rm w}\hat n}\\
&\quad=\frac{R}{d}\Big[(1-d^2)\sin\theta_{\rm w}\cos\theta_{\rm w}\cos\hat\varphi\\
&\qquad-\frac{d^2}{R^2}\sin\hat\varphi\Big].
\end{aligned}
\label{eq:dHwell}
\end{equation}
The states $|g_R\rangle$ and $|e_R\rangle$ have opposite parity, so the $\cos\hat\varphi$ term has no matrix element between them and only the $\sin\hat\varphi$ term with coefficient $dE_{J\Sigma}/R$ remains, which is Eq.~\eqref{eq:VTwell}. No approximation enters. A direct comparison with the diagonalization of Eq.~\eqref{eq:VT} at 41 bias points from $0$ to $0.45\pi$ and at the lower sweet spot gives relative deviations below $2\times10^{-15}$ for $d=10\%$, $30\%$, and $50\%$.

For unequal junction capacitances the symmetric gauge acquires a residual cross term. With $C_{J1}\neq C_{J2}$, the kinetic energy is
\begin{equation}
\begin{aligned}
T&=\frac12\Big(\frac{\Phi_0}{2\pi}\Big)^2\Big[C_\Sigma\dot\varphi^2+2(C_{J2}-C_{J1})\dot\varphi\dot\varphi_x\\
&\qquad\qquad+C_{J\Sigma}\dot\varphi_x^2\Big],
\end{aligned}
\end{equation}
where the factor of two in the cross term follows directly from expanding $C_{J1}(\dot\varphi-\dot\varphi_x)^2+C_{J2}(\dot\varphi+\dot\varphi_x)^2$, with $C_{J\Sigma}=C_{J1}+C_{J2}$. After the Legendre transformation the term proportional to $\dot\varphi_x^2$ is a pure time function and drops out, leaving
\begin{equation}
H=H_{\rm sym}-\hbar\frac{\Delta C}{C_\Sigma}\dot\varphi_x\hat n,
\qquad \Delta C=C_{J2}-C_{J1},
\label{eq:capres}
\end{equation}
where $H_{\rm sym}$ is Eq.~\eqref{eq:H} with $C_\Sigma=C_s+C_{J1}+C_{J2}$. For equal capacitances $\Delta C=0$ and Eq.~\eqref{eq:capres} reduces to Eq.~\eqref{eq:H}. The equal-capacitance approximation is controlled by $C_{J1},C_{J2}\ll C_s$, not by any assumption that the relative capacitance asymmetry is small: both $C_J$ and $E_J$ scale with junction area, so their relative asymmetries can be comparable.

As a conservative benchmark take $C_{J1}=3\,\mathrm{fF}$, $C_{J2}=1\,\mathrm{fF}$, $C_{J1}/C_{J2}=E_{J1}/E_{J2}=3$, and $C_\Sigma=90\,\mathrm{fF}$, giving $C_s=86\,\mathrm{fF}$ and $\Delta C/C_\Sigma=-0.0222$. On resonance the residual term is in phase with the inductive drive; it renormalizes the transverse matrix element by $\Delta V_T/V_T\simeq(\Delta C/C_\Sigma)/d=-4.44\%$ for this benchmark, and the five-level evolution at $\delta\Phi/\Phi_0=0.5\%$ gives $-4.40\%$. For $C_{J1}/C_{J2}=3$ and $d=0.5$ this fractional shift equals $-c_J$ with $c_J=(C_{J1}+C_{J2})/C_\Sigma$, so it scales with the total junction-capacitance fraction rather than with the asymmetry. With amplitude recalibration, the five-level $15\,\mathrm{ns}$ DRAG gate including this term reaches process infidelity $1.35\times10^{-7}$ and leakage $1.19\times10^{-7}$, compared with $1.15\times10^{-7}$ and $1.01\times10^{-7}$ for equal capacitances; without recalibration the $-4.4\%$ rate offset gives $1.22\times10^{-3}$ infidelity.

Recalibration absorbs the rate shift but not the small change in leakage, and smaller junction capacitances reduce the residual in proportion. Device design should therefore keep the junction capacitances proportional to the junction areas.

In the literature the transverse coefficient is sometimes written $2dE_J$ with $E_J=E_{J\Sigma}/2$ the mean single-junction energy. The two forms are identical, $2dE_J=dE_{J\Sigma}$; substituting the total energy $E_{J\Sigma}$ for $E_J$ in this form doubles the rate and quarters $T_1^Z$, so the convention must be fixed before comparing numbers.

\section{Bessel expansion at finite swing}\label{app:B}

Expand $\cos\varphi_x(t)$ and $\sin\varphi_x(t)$ for $\varphi_x(t)=\varphi_x^0+\theta_{\rm ac}\cos\omega_dt$ with $\omega_d=2\pi f_d$, using the Jacobi-Anger identity:
\begin{equation}
\begin{aligned}
\cos(\varphi_x^0+\theta_{\rm ac}\cos\omega_dt)&=\cos\varphi_x^0\Big[J_0(\theta_{\rm ac})\\
&\quad+2\sum_{n\ge1}(-1)^nJ_{2n}(\theta_{\rm ac})\cos2n\omega_dt\Big]\\
&\quad-\sin\varphi_x^0\Big[2\sum_{n\ge0}(-1)^nJ_{2n+1}(\theta_{\rm ac})\\
&\qquad\times\cos(2n+1)\omega_dt\Big],
\end{aligned}
\end{equation}
\begin{equation}
\begin{aligned}
\sin(\varphi_x^0+\theta_{\rm ac}\cos\omega_dt)&=\sin\varphi_x^0\Big[J_0(\theta_{\rm ac})\\
&\quad+2\sum_{n\ge1}(-1)^nJ_{2n}(\theta_{\rm ac})\cos2n\omega_dt\Big]\\
&\quad+\cos\varphi_x^0\Big[2\sum_{n\ge0}(-1)^nJ_{2n+1}(\theta_{\rm ac})\\
&\qquad\times\cos(2n+1)\omega_dt\Big].
\end{aligned}
\end{equation}

Taking the $d$ term of Eq.~\eqref{eq:H} together with the first harmonic of the sine expansion gives the coefficient $-2dE_{J\Sigma}\cos\varphi_x^0J_1(\theta_{\rm ac})\sin\hat\varphi\cos\omega_dt$; for small $\theta_{\rm ac}$, $2J_1(\theta_{\rm ac})\to\theta_{\rm ac}$, recovering $-dE_{J\Sigma}\cos\varphi_x^0\delta\varphi_x\sin\hat\varphi$ of Eq.~\eqref{eq:dH}. This agrees with Appendix B of Deve et al.~\cite{deve2026}. The $J_0(\theta_{\rm ac})$ term gives a first-order renormalization of the static Josephson energy; at $\theta_{\rm ac}=0.022$, $1-J_0\approx1.2\times10^{-4}$, which is one source of the finite-swing deviation in Sec.~\ref{sec:rabisim}.

\section{Leakage term and DRAG coefficient}\label{app:C}

In the rotating frame of Eq.~\eqref{eq:HrotDrag}, treat the $|e\rangle\leftrightarrow|f\rangle$ coupling as a perturbation of the $\{|g\rangle,|e\rangle\}$ two-level system. With complex envelope $\mathcal A(t)=A_x(t)-iA_y(t)$ and $A_y=\beta\dot A_x$, the $|e\rangle$-to-$|f\rangle$ matrix element in Eq.~\eqref{eq:HrotDrag} is $(m_{12}/2)\mathcal A^*(t)$, with detuning $\tilde\alpha$ and $|\tilde\alpha|\gg|\mathcal A|$. The first-order leakage amplitude to $|f\rangle$ is proportional to
\begin{equation}
\begin{aligned}
&\int_0^T dt\,e^{i\alpha t}\,\mathcal A^*(t)\,c_e(t)\\
&\quad=\int_0^T dt\,e^{i\alpha t}\big[A_x(t)+i\beta\dot A_x(t)\big]c_e(t),
\end{aligned}
\end{equation}
where $c_e(t)$ is the $|e\rangle$ amplitude under two-level driving.

Integrating the second term by parts gives an endpoint term proportional to $A_x(T)e^{i\alpha T}-A_x(0)$, which vanishes for the centered cosine envelope, plus a bulk term $\beta\alpha\int dt\,e^{i\alpha t}A_x(t)c_e(t)$ and a smaller term involving $\dot c_e/\alpha$. At leading order in $|\mathcal A/\alpha|$ the total leakage amplitude therefore contains the factor $1+\beta\alpha$, which cancels for
\begin{equation}
\beta=-\frac{1}{\alpha}=\frac{1}{2\pi|\tilde\alpha|}.
\end{equation}

The factor $m_{12}$ multiplies both the leakage and the correction terms, so the result is independent of $m_{12}/m_{01}$ and depends only on $|\tilde\alpha|$. This agrees with the numerical scan minimum of $\beta=0.660\,\mathrm{ns}$ at $T=15\,\mathrm{ns}$, which lies $0.4\%$ below the analytic value $0.6628\,\mathrm{ns}$ because of the finite pulse edge width and higher-order terms in $|\mathcal A/\alpha|$, and it matches the charge-DRAG result.

\section{Numerical methods, convergence, and lower sweet spot}\label{app:D}

All calculations use only the Julia standard library, with no network access and no external data. Charge-basis diagonalization uses a cutoff of $N=25$ charge states on each side after convergence checks at $N=15$, $25$, $40$, and $60$, which agree to machine precision. The circuit schematic of Fig.~\ref{fig:circuit} was drawn with QuCAT, a quantum-circuit analyzer tool~\cite{gely2020}.

The charge-basis model of Sec.~\ref{sec:model} supplies the spectrum, the selection-rule curves, the offset-charge scan, and the direct-modulation dynamics of Sec.~\ref{sec:rabisim}. The gauge check of Appendix~\ref{app:A} uses $d=0.50$, $\varphi_x(t)=0.15\sin(2\pi\times0.2\,\mathrm{GHz}\times t)$, $T=1\,\mathrm{ns}$, $\Delta t=2\times10^{-4}\,\mathrm{ns}$, and 17 charge states; the time-dependent error is $4.4\times10^{-8}$ with the induced term and $0.0477$ without it. The level cutoff of the direct-modulation propagation is converged at four, five, and six levels to $1.9\times10^{-7}\,\mathrm{GHz}$, and halving its time step changes the fitted rate by $0.005\%$.

At $\varphi_x^0=0.3\pi$ and $0.45\pi$ the five-level fit deviates from Eq.~\eqref{eq:OmegaR} by $-0.20\%$ and $-0.69\%$ for $d=10\%$, $-0.57\%$ and $-1.58\%$ for $d=30\%$, and $-1.05\%$ and $-1.91\%$ for $d=50\%$. The junction-capacitance check gives $\Delta V_T/V_T=-4.40\%$ at $\Delta C/C_\Sigma=-0.0222$. The charge-DRAG reference repeats the five-level optimization of Sec.~\ref{sec:duration} for the charge number operator on the $40\,\mathrm{aF}$ port: at $T=15\,\mathrm{ns}$ it gives unitary process infidelity $1.23\times10^{-7}$ and leakage $1.10\times10^{-7}$, six-level and 300000-step agreement within $0.04\%$, and with port relaxation at $T_1^{\rm XY}=1.145\,\mathrm{ms}$ Lindblad process and average gate infidelities $6.66\times10^{-6}$ and $4.48\times10^{-6}$.

The coherence-budget evaluation verifies $(\Omega_R^Z)^2T_1^Z/(4P_{\rm chip}/\hbar\omega_q)=1$ to machine precision. Its bandwidth scans cover $f_{\rm low}$ from $1\,\mathrm{Hz}$ to $10\,\mathrm{kHz}$, $f_{\rm high}$ from $1\,\mathrm{MHz}$ to $10\,\mathrm{GHz}$, and amplitude factors $0.5$ to $2$, and their results are summarized in Appendix~\ref{app:E}. The multilevel phase-diagram scan uses a $253\times101$ grid of drive frequency and amplitude with a $5\,\mu\mathrm{s}$ window sampled at $1\,\mathrm{ns}$; the half-transfer amplitude is found by optimizing the drive frequency within $1.5\,\mathrm{MHz}$ of the Stark-shifted two-photon line, and the five-level lab-frame check runs at the fixed nominal frequency with a $0.01\,\mathrm{ns}$ time step.

The gate calibration minimizes the projected process infidelity over the drive detuning and amplitude scale with $\beta$ fixed at $\beta^*$. The rotating-wave search brackets the detuning on 41 points within $\pm0.04\,\mathrm{GHz}$ and then uses 30 golden-section iterations per coordinate over three alternating passes, with the scale bounds $0.85$ to $1.15$, at 3200 Runge-Kutta steps per nanosecond of pulse duration for the search and the final value alike; doubling the step count changes the DRAG infidelity by $0.1\%$ at $T=15\,\mathrm{ns}$ and by $13\%$ at $T=60\,\mathrm{ns}$, where it is $2.0\times10^{-13}$; the full-model search uses $\pm0.01\,\mathrm{GHz}$ and $\pm0.03$ around the rotating-wave calibration with 26 iterations per coordinate over three passes at 100000 steps. Every search runs at enough steps for the discretization error of the infidelity to stay below the value being minimized.

Final values use 200000 steps, and refinement to 300000 steps changes the full-model infidelity by $0.05\%$. DRAG suppresses the error by more than two orders of magnitude in the rotating-wave model and by a factor of 469 in the full five-level model at $T=15\,\mathrm{ns}$, and the five- and six-level full models agree within $0.02\%$.

The Lindblad solver propagates the four qubit-subspace operator-basis inputs $|g\rangle\langle g|$, $|g\rangle\langle e|$, $|e\rangle\langle g|$, and $|e\rangle\langle e|$ with jump operators for amplitude damping, thermal excitation, and pure dephasing at 200000 steps. The driven-state estimate uses the diagonal difference $\langle e|\cos\hat\varphi|e\rangle-\langle g|\cos\hat\varphi|g\rangle=-0.1654$ in the five-level eigenbasis, the peak phase $0.00870\,\mathrm{rad}$, and $\sigma_\varphi=\pi\sigma_x=1.16\times10^{-4}\,\mathrm{rad}$, giving a peak derivative of $22.8\,\mathrm{MHz}$ per rad and an instantaneous jitter of $2.6\,\mathrm{kHz}$. The parasitic-capacitance bound is a linear open-port scaling from the $40\,\mathrm{aF}$ reference electrode.

The robustness map uses a $31\times21$ grid of detuning offsets from $-1.5$ to $1.5\,\mathrm{MHz}$ and relative amplitude scales from $-2.5\%$ to $2.5\%$ in the five-level full model at 100000 steps. The drift scan varies $E_{J\Sigma}$ and $C_\Sigma$ by $\pm0.5\%$ and $\pm1\%$ and $d$ by $\pm2\%$ with the static $f_{01}$ tracked, and the bandwidth scan applies an ideal sharp low-pass with cutoff from 4.5 to $8.0\,\mathrm{GHz}$ to the full synthesized waveform in the three-level rotating-wave model at 20000 steps.

At the lower sweet spot $\varphi_x^0=\pi/2$ with the baseline $d=0.50$, the exact charge-basis spectrum gives $f_{01}=3457.90\,\mathrm{MHz}$, $\tilde\alpha=-256.3\,\mathrm{MHz}$, $E_J^{\rm eff}/E_C=36.7$, $m_{01}^{\cos}=0.4385$, and $V_T=6.928\,\mathrm{GHz}$, which corresponds to $150.7\,\mathrm{MHz}$ at the baseline flux swing. The spectrum converges at $N=25$, $35$, and $50$. Scanning $n_g$ from 0 to 0.5 shifts $f_{01}$ by $-0.098\,\mathrm{MHz}$, sweeps $\tilde\alpha$ from $-256.3$ to $-253.6\,\mathrm{MHz}$, and changes $V_T$ by $-0.19\,\mathrm{MHz}$; the direct-modulation fit at $\delta\Phi/\Phi_0=0.1\%$ agrees with the analytic formula to $-0.09\%$. At the same $50\,\Omega$ port, $M=5\,\mathrm{pH}$, and $P_{\rm chip}=-72.9\,\mathrm{dBm}$, its transverse coupling gives $f_R^Z=150.7\,\mathrm{MHz}$ and $T_1^Z=0.0998\,\mathrm{ms}$, compared with $65.36\,\mathrm{MHz}$ and $0.368\,\mathrm{ms}$ at the upper spot.

\section{Noise-bandwidth and sequence-filter sensitivity}\label{app:E}

The quiet-window half-width responds differently to noise bandwidth and amplitude. Changing $f_{\rm low}$ or $f_{\rm high}$ changes $\sigma_x$ only through the logarithmic ratio. At fixed $f_{\rm low}=1\,\mathrm{kHz}$, raising $f_{\rm high}$ from $1\,\mathrm{MHz}$ to $10\,\mathrm{GHz}$ lowers $T_{\rm floor}$ from $30.4\,\mathrm{ms}$ to $13.0\,\mathrm{ms}$ and narrows the $d=50\%$ quiet-window half-width from $8.55\times10^{-4}\,\Phi_0$ to $5.60\times10^{-4}\,\Phi_0$, while the grid optimum $d_{\rm peak}$ moves from $6.4\%$ to $9.6\%$. Extending $f_{\rm low}$ down to $1\,\mathrm{Hz}$ at $f_{\rm high}=1\,\mathrm{GHz}$ gives $\sigma_x=4.53\times10^{-5}$, $T_{\rm floor}=10.1\,\mathrm{ms}$, and a half-window of $4.93\times10^{-4}\,\Phi_0$ at $d=50\%$. In contrast, changing $A_\Phi$ scales the floor as $1/A_\Phi^2$ and the half-window as $1/A_\Phi$: at $0.5$ times the reference amplitude $T_{\rm floor}=60.8\,\mathrm{ms}$, the $d=50\%$ half-window is $1.21\times10^{-3}\,\Phi_0$, and $d_{\rm peak}=4.5\%$; at $2$ times the reference amplitude $T_{\rm floor}=3.80\,\mathrm{ms}$, the half-window is $3.02\times10^{-4}\,\Phi_0$, and $d_{\rm peak}=17.9\%$.

A finite measurement sequence filters high-frequency noise, so the fixed-window quasistatic variance should be checked against the sequence filter function. For a Ramsey sequence of total duration $T$ the phase variance is
\begin{equation}
\langle\phi^2\rangle_T=(2\pi\times10^9 S)^2 (A_\Phi/\Phi_0)^2\int_{f_{\rm low}}^{f_{\rm high}}\frac{df}{f}\,|W(f,T)|^2,
\label{eq:ramseyvar}
\end{equation}
with the Ramsey filter $|W_{\rm R}|^2=\sin^2(\pi fT)/(\pi f)^2$ and the spin-echo filter $|W_{\rm E}|^2=4\sin^4(\pi fT/2)/(\pi f)^2$, where $W$ is the dimensionless filter function of the sequence, $S$ the dispersion slope of Eq.~\eqref{eq:S} in GHz, $f$ in Hz, and $T$ in s. At the benchmark bias $\Delta\Phi/\Phi_0=10^{-3}$, where the quasistatic formula gives $T_\varphi^*=0.222\,\mathrm{ms}$, the Ramsey filter with the same $1\,\mathrm{kHz}$ to $1\,\mathrm{GHz}$ window keeps $\langle\phi^2\rangle_T$ below $0.06$ for all $T$ and never reaches the $1/\sqrt{e}$ point, because the noise above $1/T$ is filtered out.

Extending the lower cutoff to $1\,\mathrm{Hz}$ raises $\sigma_x$ to $4.53\times10^{-5}$ and gives $T_\varphi^*=0.182\,\mathrm{ms}$ quasistatically, whereas the Ramsey and echo filters give $0.309\,\mathrm{ms}$ and $0.993\,\mathrm{ms}$. At $\Delta\Phi/\Phi_0=10^{-2}$ the reference window gives $0.0222\,\mathrm{ms}$ quasistatically against $0.0599\,\mathrm{ms}$ for Ramsey and $0.100\,\mathrm{ms}$ for echo. Solving for the bias offset at which the sequence-filtered coherence time equals $T_1^Z$ gives half-widths of $4.17\times10^{-3}\,\Phi_0$ for Ramsey and $3.05\times10^{-3}\,\Phi_0$ for echo over the reference $1\,\mathrm{kHz}$ to $1\,\mathrm{GHz}$ band, and $8.50\times10^{-4}\,\Phi_0$ and $2.70\times10^{-3}\,\Phi_0$ for the extended $1\,\mathrm{Hz}$ to $1\,\mathrm{GHz}$ band, several times wider than the quasistatic worst-case half-width. The second-order floor $T_{\rm floor}$ retains the quasistatic convention.

\section{Cryogenic wiring and shared-line crosstalk}\label{app:F}

The combiner, a room-temperature bias tee and diplexer~\cite{dalton2026} or a cryogenic diplexer at the mixing-chamber plate~\cite{manenti2021}, merges the dc bias and the microwave tone onto one line. Its low-frequency arm carries the bias and the slow flux tuning and is low-pass filtered below $\omega_q/2\pi$, while its heavily attenuated microwave arm carries the $5\,\mathrm{GHz}$ gate tone. The combiner location sets the coax count: the room-temperature option joins the two arms before the cryostat, and the cryogenic option keeps two arms down to the mixing-chamber plate. The cryogenic-diplexer layout therefore saves the on-chip capacitive port, not a cryogenic coax. Whether a single coax can also carry the dc bias is quantified next.

Practical cryogenic diplexers and bias tees are not lossless. An extra $3\,\mathrm{dB}$ insertion loss in the microwave arm halves the power reaching the chip and lowers $f_R^Z$ by $\sqrt{2}$ at fixed source power; impedance ripple and parasitic box modes add a frequency-dependent port admittance and an extra loss channel, so the exact relation of Eq.~\eqref{eq:universal} acquires corrections and the usable attenuation window shifts. These nonidealities favor keeping the microwave and dc arms separate down to the mixing-chamber stage; their effect on the gate error is not included in the budget of Sec.~\ref{sec:openbudget}.

One coaxial line through the cryostat cannot satisfy both the dc-bias current and the 5 GHz attenuation requirement at the baseline mutual inductance. The 5 GHz tone needs the $65$ to $73\,\mathrm{dB}$ window of Sec.~\ref{sec:stability}, and broadband attenuators act on the dc bias as well. A source of available power $P$ drives a dc current $I=\sqrt{4P/R_0}$ into a shorted line, twice its matched current; the gate-tone amplitude $I_0=\sqrt{8P_{\rm chip}/R_0}$ of Sec.~\ref{sec:rate} is a peak amplitude, so the dc bias needs its own conversion. Tuning the flux by $0.45\,\Phi_0$ at $M=5\,\mathrm{pH}$ requires $186\,\mu\mathrm{A}$, which corresponds to $P_{\rm chip}=I^2R_0/4=-33.6\,\mathrm{dBm}$.

On a common 66, 70, or 73 dB chain this bias would demand 32.4, 36.4, or 39.4 dBm from the room-temperature source, 32 to 39 dB above a typical source ceiling of 0 dBm, one milliwatt. At 66 dB with a 20 dB first stage at 4 K, the 4 K stage alone would absorb about 1.7 W. With a 0 dBm source the maximum bias flux that a 66 to 73 dB common chain can deliver is only $0.011$ to $0.0048\,\Phi_0$, sufficient for small static offsets near the sweet spot but not for full-range tuning; reaching $0.45\,\Phi_0$ through such a chain would require $M=208$ to $465\,\mathrm{pH}$, which would shorten $T_1^Z$ to $0.21$ to $0.043\,\mu\mathrm{s}$ and is ruled out by Purcell decay.

A true single-coax-per-qubit cryostat line therefore needs either a much larger mutual inductance or a frequency-selective attenuation path with a low-loss dc arm. The $62.6\,\mathrm{pH}$ line of Ref.~\cite{dalton2026} reduces the $0.45\,\Phi_0$ current to $14.9\,\mu\mathrm{A}$ and uses $41\,\mathrm{dB}$ attenuation at dc against $66\,\mathrm{dB}$ at $5\,\mathrm{GHz}$; even with that $62.6\,\mathrm{pH}$ inductance, a broadband $66\,\mathrm{dB}$ chain would still require $10.4\,\mathrm{dBm}$.

We compare three layouts under these constraints. An independent XY plus Z layout uses two on-chip ports and two low-temperature coaxes; its Z line is low-pass filtered and contributes no Purcell loss, so the lifetime is set by the XY port at $T_1^{\rm XY}=1.145\,\mathrm{ms}$. A cryogenic diplexer keeps two low-temperature coaxes but removes the on-chip capacitive port; the flux channel then relaxes through the broadband Z port at $T_1^Z=0.368\,\mathrm{ms}$, needs $4.9\,\mathrm{dB}$ more thermal attenuation than an XY line at equal photon occupancy, and its dc arm can carry up to $33.6\,\mathrm{dB}$ of attenuation and still pass the $186\,\mu\mathrm{A}$ needed for $0.45\,\Phi_0$ from a $0\,\mathrm{dBm}$ source. A single on-chip low-pass line with $M=62.6\,\mathrm{pH}$ and $41\,\mathrm{dB}$ dc attenuation needs only $14.9\,\mu\mathrm{A}$ for $0.45\,\Phi_0$, while its $41\,\mathrm{dB}$ dc path passes $80\,\mu\mathrm{A}$ from a $0\,\mathrm{dBm}$ source; with the same $66\,\mathrm{dB}$ broadband chain it would still require $10.4\,\mathrm{dBm}$ at room temperature.

For ideal reflecting ports the gate error at equal incident power is the same in the three layouts, because the speed-to-loss relation of Eq.~\eqref{eq:universal} is the same; a stopband filter or a lossy diplexer adds the corrections noted above. The layouts differ in on-chip port count, low-temperature coax count, dc attenuation, thermal load, and crosstalk. The on-chip filter additionally places $30\,\mathrm{dB}$ of stopband rejection at the qubit frequency, whereas the diplexer relies on discrete filtering. A Z line shared between several qubits adds the transverse crosstalk discussed below.

The dc arm carries the bias current. At the sweet spot this current is zero; for the reference-tone amplitude $I_0=2.865\,\mu\mathrm{A}$, a line with $R_{\rm line}=1\,\Omega$ and $0.2\,\mu\mathrm{m}^2$ cross section has a peak dissipation of $8.2\,\mathrm{pW}$ and a peak current density of $1.4\times10^3\,\mathrm{A/cm^2}$, or $4.1\,\mathrm{pW}$ and $1.0\times10^3\,\mathrm{A/cm^2}$ cycle-averaged; the $15\,\mathrm{ns}$ gate peak is $8.0\,\mathrm{dB}$ lower, so these are conservative bounds. Tuning the flux by $0.45\,\Phi_0$ requires a dc current of about $186\,\mu\mathrm{A}$, which dissipates about $35\,\mathrm{nW}$ at $9.3\times10^4\,\mathrm{A/cm^2}$, below the order-of-magnitude empirical guideline of $10^6\,\mathrm{A/cm^2}$ often quoted for aluminum electromigration; this value is a rough screening estimate, not a device-specific limit. The dc arm can therefore use a low-attenuation path. The $T_1^Z=0.368\,\mathrm{ms}$ of Sec.~\ref{sec:noise} already accounts for the noise of the same $50\,\Omega$ port; a full cryogenic-chain accounting, including higher-temperature stages, readout filtering, and material losses, remains to be performed for a specific wiring layout.

With the baseline $M=5\,\mathrm{pH}$, a dc arm attenuated by at most about 34 dB at a 0 dBm source and a 65 to 73 dB microwave arm should be brought to a cryogenic diplexer near the chip; this layout keeps two coaxial lines to the mixing-chamber stage and saves only the on-chip capacitive port and its routing. A room-temperature bias tee and diplexer sharing one coax to the chip remain compatible with gate operation at the sweet spot, where the dc current is zero and only small offset corrections are needed, but not with full-range dc tuning at this mutual inductance. One further route moves the frequency splitting onto the chip: the on-chip low-pass filter of Ref.~\cite{dalton2026} passes the dc bias while rejecting the qubit frequency by about $30\,\mathrm{dB}$ in its stopband, so a single line can carry flux bias, flux tuning, and the microwave gate; combined with the present gate protocol it could give a single line that provides X, Y, and Z control in principle.

A shared Z line also introduces flux crosstalk. For a qubit $j$ driven parasitically by the current on the line of qubit $i$ through mutual inductance $M_{ij}$, Eq.~\eqref{eq:OmegaR} gives the transverse rate ratio $\Lambda_{ji}=\Omega_j/\Omega_i\simeq d_jM_{ij}/(d_iM_{ii})$ for similar qubits, linear in $M_{ij}$. With the baseline $M_{ii}=5\,\mathrm{pH}$, parasitic values $M_{ij}=0.05$, $0.1$, $0.5$, and $1\,\mathrm{pH}$ give $-40$, $-34$, $-20$, and $-14\,\mathrm{dB}$. For a frequency-degenerate neighbor driven during the $\pi/2$ rotation of the $15\,\mathrm{ns}$ SX gate, the parasitic rotation angle is $(\pi/2)\Lambda_{ji}$, and the worst-case population error $\sin^2(\pi\Lambda_{ji}/4)$, that of a neighbor prepared in a computational state, reaches about $6.2\times10^{-5}$, $2.5\times10^{-4}$, $6.2\times10^{-3}$, and $2.4\times10^{-2}$ at these four couplings.

The rotation-angle bound covers near-resonant qubits over a single gate. A detuned neighbor with detuning $\Delta$ and parasitic Rabi rate $f_j=\Lambda_{ji}f_R$ acquires instead an ac-Stark frequency shift of order $f_j^2/(4\Delta)$, which falls as $1/\Delta$. Rotation errors of successive gates add coherently rather than in quadrature. The mutual inductance is broadband and offers no frequency selectivity; at the sweet spot the longitudinal crosstalk $(\partial f_{01}/\partial\Phi)M_{ij}I_i$, with $I_i$ the current on line $i$, vanishes to first order, so parking every qubit at its own sweet spot removes the longitudinal part but leaves the transverse Rabi crosstalk. Suppressing the transverse part therefore still calls for local Z lines, shielding, optimized loop geometry, and frequency detuning.

\bibliography{refs}

@article{chiorescu2004,
  author = {Chiorescu, I. and Bertet, P. and Semba, K. and Nakamura, Y. and Harmans, C. J. P. M. and Mooij, J. E.},
  title = {Coherent dynamics of a flux qubit coupled to a harmonic oscillator},
  journal = {Nature},
  volume = {431},
  pages = {159},
  year = {2004},
  doi = {10.1038/nature02831},
}

@article{plourde2005,
  author = {Plourde, B. L. T. and Robertson, T. L. and Reichardt, P. A. and Hime, T. and Linzen, S. and Wu, C.-E. and Clarke, J.},
  title = {Flux qubits and readout device with two independent flux lines},
  journal = {Phys. Rev. B},
  volume = {72},
  pages = {060506(R)},
  year = {2005},
  doi = {10.1103/PhysRevB.72.060506},
}

@article{yoshihara2006,
  author = {Yoshihara, F. and Harrabi, K. and Niskanen, A. O. and Nakamura, Y. and Tsai, J. S.},
  title = {Decoherence of flux qubits due to 1/f flux noise},
  journal = {Phys. Rev. Lett.},
  volume = {97},
  pages = {167001},
  year = {2006},
  doi = {10.1103/PhysRevLett.97.167001},
}

@article{strand2013,
  author = {Strand, J. D. and Ware, M. and Beaudoin, F. and Ohki, T. A. and Johnson, B. R. and Blais, A. and Plourde, B. L. T.},
  title = {First-order sideband transitions with flux-driven asymmetric transmon qubits},
  journal = {Phys. Rev. B},
  volume = {87},
  pages = {220505(R)},
  year = {2013},
  doi = {10.1103/PhysRevB.87.220505},
}

@phdthesis{ware2015,
  author = {Ware, M.},
  title = {Flux-Tunable Superconducting Transmons for Quantum Information Processing},
  school = {Syracuse University},
  year = {2015},
  url = {https://surface.syr.edu/etd/249},
  note = {\url{https://surface.syr.edu/etd/249}},
}

@article{sete2017,
  author = {Sete, E. A. and Reagor, M. J. and Didier, N. and Rigetti, C. T.},
  title = {Charge- and flux-insensitive tunable superconducting qubit},
  journal = {Phys. Rev. Applied},
  volume = {8},
  pages = {024004},
  year = {2017},
  doi = {10.1103/PhysRevApplied.8.024004},
}

@article{didier2018,
  author = {Didier, N. and Sete, E. A. and da Silva, M. P. and Rigetti, C.},
  title = {Analytical modeling of parametrically modulated transmon qubits},
  journal = {Phys. Rev. A},
  volume = {97},
  pages = {022330},
  year = {2018},
  doi = {10.1103/PhysRevA.97.022330},
}

@article{you2019,
  author = {You, X. and Sauls, J. A. and Koch, J.},
  title = {Circuit quantization in the presence of time-dependent external flux},
  journal = {Phys. Rev. B},
  volume = {99},
  pages = {174512},
  year = {2019},
  doi = {10.1103/PhysRevB.99.174512},
}

@article{bryon2023,
  author = {Bryon, J. and Weiss, D. K. and You, X. and Sussman, S. and Croot, X. and Huang, Z. and Koch, J. and Houck, A. A.},
  title = {Time-dependent magnetic flux in devices for circuit quantum electrodynamics},
  journal = {Phys. Rev. Applied},
  volume = {19},
  pages = {034031},
  year = {2023},
  doi = {10.1103/PhysRevApplied.19.034031},
}

@article{lu2026,
  author = {Lu, Y. and Zhao, T. and Valli{\`e}res, A. and Smith, K. C. and Weiss, D. and You, X. and Zhang, Y. and Ganjam, S. and Maiti, A. and Garmon, J. W. O. and Mundhada, S. and Huang, Z. and Mondragon-Shem, I. and Girvin, S. M. and Koch, J. and Schoelkopf, R. J.},
  title = {Systematic construction of time-dependent {Hamiltonians} for microwave-driven {Josephson} circuits},
  journal = {PRX Quantum},
  volume = {7},
  pages = {033039},
  year = {2026},
  doi = {10.1103/4kfd-kqdg},
}

@article{koch2007,
  author = {Koch, J. and Yu, T. M. and Gambetta, J. and Houck, A. A. and Schuster, D. I. and Majer, J. and Blais, A. and Devoret, M. H. and Girvin, S. M. and Schoelkopf, R. J.},
  title = {Charge-insensitive qubit design derived from the {Cooper} pair box},
  journal = {Phys. Rev. A},
  volume = {76},
  pages = {042319},
  year = {2007},
  doi = {10.1103/PhysRevA.76.042319},
}

@article{blais2021,
  author = {Blais, A. and Grimsmo, A. L. and Girvin, S. M. and Wallraff, A.},
  title = {Circuit quantum electrodynamics},
  journal = {Rev. Mod. Phys.},
  volume = {93},
  pages = {025005},
  year = {2021},
  doi = {10.1103/RevModPhys.93.025005},
}

@article{motzoi2009,
  author = {Motzoi, F. and Gambetta, J. M. and Rebentrost, P. and Wilhelm, F. K.},
  title = {Simple pulses for elimination of leakage in weakly nonlinear qubits},
  journal = {Phys. Rev. Lett.},
  volume = {103},
  pages = {110501},
  year = {2009},
  doi = {10.1103/PhysRevLett.103.110501},
}

@article{gambetta2011,
  author = {Gambetta, J. M. and Motzoi, F. and Merkel, S. T. and Wilhelm, F. K.},
  title = {Analytic control methods for high-fidelity unitary operations in a weakly nonlinear oscillator},
  journal = {Phys. Rev. A},
  volume = {83},
  pages = {012308},
  year = {2011},
  doi = {10.1103/PhysRevA.83.012308},
}

@article{manenti2021,
  author = {Manenti, R. and Sete, E. A. and Chen, A. Q. and Kulshreshtha, S. and Yeh, J.-H. and Oruc, F. and Bestwick, A. and Field, M. and Jackson, K. and Poletto, S.},
  title = {Full control of superconducting qubits with combined on-chip microwave and flux lines},
  journal = {Appl. Phys. Lett.},
  volume = {119},
  pages = {144001},
  year = {2021},
  doi = {10.1063/5.0065517},
}

@article{hyyppa2024,
  author = {Hyypp{\"a}, E. and Veps{\"a}l{\"a}inen, A. and Papi{\v{c}}, M. and Chan, C. F. and Inel, S. and Landra, A. and Liu, W. and Luus, J. and Marxer, F. and Ockeloen-Korppi, C. and Orbell, S. and Tarasinski, B. and Heinsoo, J.},
  title = {Reducing leakage of single-qubit gates for superconducting quantum processors using analytical control pulse envelopes},
  journal = {PRX Quantum},
  volume = {5},
  pages = {030353},
  year = {2024},
  doi = {10.1103/PRXQuantum.5.030353},
}

@unpublished{deve2026,
  author = {Deve, S. and Villiers, M. and Morssink, M. A. and Dekker, R. C. and Steele, G. A.},
  title = {Collapse and inversion of the {Josephson} potential in a strongly driven superconducting circuit},
  year = {2026},
  eprint = {2607.14344},
  archivePrefix = {arXiv},
  doi = {10.48550/arXiv.2607.14344},
}

@article{gulacsi2026,
  author = {Gul{\'a}csi, B. and Burkard, G.},
  title = {Inherent flux crosstalk and coupler-driven single-qubit gates in superconducting circuits},
  journal = {Phys. Rev. Applied},
  volume = {26},
  pages = {044056},
  year = {2026},
  doi = {10.1103/q2j3-mftf},
}

@unpublished{dalton2026,
  author = {Dalton, K. and Dridi, N. and Dhande, V. and Chen, Z.-Y. and Colao Zanuz, D. and Besedin, I. and Wallraff, A.},
  title = {Microwave drive and flux bias of superconducting qubits with a single line per qubit},
  year = {2026},
  eprint = {2612.13470},
  archivePrefix = {arXiv},
  doi = {10.48550/arXiv.2612.13470},
}

@unpublished{valadares2026,
  author = {Valadares, F. and Dorogov, A. and Krisnanda, T. and Loke, M. C. and Huang, N.-N. and Song, P. and Gao, Y. Y.},
  title = {Flux-activated resonant control of a bosonic quantum memory},
  year = {2026},
  eprint = {2602.18122},
  archivePrefix = {arXiv},
  doi = {10.48550/arXiv.2602.18122},
}

@article{liu2025,
  author = {Liu, S. and Bordoloi, A. and Issokson, J. and Levy, I. and Vavilov, M. G. and Shabani, J. and Manucharyan, V. E.},
  title = {Strongly anharmonic flux-tunable transmon based on {InAs-Al 2D} heterostructure},
  journal = {Nat. Commun.},
  volume = {17},
  pages = {740},
  year = {2026},
  doi = {10.1038/s41467-025-67420-1},
}

@phdthesis{sank2014,
  author = {Sank, D. T.},
  title = {Fast, Accurate State Measurement in Superconducting Qubits},
  school = {University of California, Santa Barbara},
  year = {2014},
  url = {https://alexandria.ucsb.edu/lib/ark:/48907/f3w0942t},
  note = {\url{https://alexandria.ucsb.edu/lib/ark:/48907/f3w0942t}},
}

@article{clerk2010,
  author = {Clerk, A. A. and Devoret, M. H. and Girvin, S. M. and Marquardt, F. and Schoelkopf, R. J.},
  title = {Introduction to quantum noise, measurement, and amplification},
  journal = {Rev. Mod. Phys.},
  volume = {82},
  pages = {1155},
  year = {2010},
  doi = {10.1103/RevModPhys.82.1155},
}

@article{yin2022,
  author = {Yin, Z. and Li, C. and Allcock, J. and Zheng, Y. and Gu, X. and Dai, M. and Zhang, S. and An, S.},
  title = {Shortcuts to adiabaticity for open systems in circuit quantum electrodynamics},
  journal = {Nat. Commun.},
  volume = {13},
  pages = {188},
  year = {2022},
  doi = {10.1038/s41467-021-27900-6},
}

@article{zhou2021,
  author = {Zhou, Y. and Zhang, Z. and Yin, Z. and Huai, S. and Gu, X. and Xu, X. and Allcock, J. and Liu, F. and Xi, G. and Yu, Q. and Zhang, H. and Zhang, M. and Li, H. and Song, X. and Wang, Z. and Zheng, D. and An, S. and Zheng, Y. and Zhang, S.},
  title = {Rapid and unconditional parametric reset protocol for tunable superconducting qubits},
  journal = {Nat. Commun.},
  volume = {12},
  pages = {5924},
  year = {2021},
  doi = {10.1038/s41467-021-26205-y},
}

@unpublished{hu2024,
  author = {Hu, J. and Li, D. and Qie, Y. and Yin, Z. and Kockum, A. F. and Nori, F. and An, S.},
  title = {Engineering the environment of a superconducting qubit with an artificial giant atom},
  year = {2024},
  eprint = {2410.15377},
  archivePrefix = {arXiv},
  doi = {10.48550/arXiv.2410.15377},
}

@article{an2016,
  author = {An, S. and Lv, D. and del Campo, A. and Kim, K.},
  title = {Shortcuts to adiabaticity by counterdiabatic driving for trapped-ion displacement in phase space},
  journal = {Nat. Commun.},
  volume = {7},
  pages = {12999},
  year = {2016},
  doi = {10.1038/ncomms12999},
}

@article{krantz2019,
  author = {Krantz, P. and Kjaergaard, M. and Yan, F. and Orlando, T. P. and Gustavsson, S. and Oliver, W. D.},
  title = {A quantum engineer's guide to superconducting qubits},
  journal = {Appl. Phys. Rev.},
  volume = {6},
  pages = {021318},
  year = {2019},
  doi = {10.1063/1.5089550},
}

@article{schreier2008,
  author = {Schreier, J. A. and Houck, A. A. and Koch, J. and Schuster, D. I. and Johnson, B. R. and Chow, J. M. and Gambetta, J. M. and Majer, J. and Frunzio, L. and Devoret, M. H. and Girvin, S. M. and Schoelkopf, R. J.},
  title = {Suppressing charge noise decoherence in superconducting charge qubits},
  journal = {Phys. Rev. B},
  volume = {77},
  pages = {180502(R)},
  year = {2008},
  doi = {10.1103/PhysRevB.77.180502},
}

@article{houck2008,
  author = {Houck, A. A. and Schreier, J. A. and Johnson, B. R. and Chow, J. M. and Koch, J. and Gambetta, J. M. and Schuster, D. I. and Frunzio, L. and Devoret, M. H. and Girvin, S. M. and Schoelkopf, R. J.},
  title = {Controlling the spontaneous emission of a superconducting transmon qubit},
  journal = {Phys. Rev. Lett.},
  volume = {101},
  pages = {080502},
  year = {2008},
  doi = {10.1103/PhysRevLett.101.080502},
}

@article{barends2013,
  author = {Barends, R. and Kelly, J. and Megrant, A. and Sank, D. and Jeffrey, E. and Chen, Y. and Yin, Y. and Chiaro, B. and Mutus, J. and Neill, C. and O'Malley, P. and Roushan, P. and Wenner, J. and White, T. C. and Cleland, A. N. and Martinis, J. M.},
  title = {Coherent {Josephson} qubit suitable for scalable quantum integrated circuits},
  journal = {Phys. Rev. Lett.},
  volume = {111},
  pages = {080502},
  year = {2013},
  doi = {10.1103/PhysRevLett.111.080502},
}

@article{vool2017,
  author = {Vool, U. and Devoret, M. H.},
  title = {Introduction to quantum electromagnetic circuits},
  journal = {Int. J. Circuit Theory Appl.},
  volume = {45},
  pages = {897},
  year = {2017},
  doi = {10.1002/cta.2359},
}

@article{rol2019,
  author = {Rol, M. A. and Battistel, F. and Malinowski, F. K. and Bultink, C. C. and Tarasinski, B. M. and Vollmer, R. and Haider, N. and Muthusubramanian, N. and Bruno, A. and Terhal, B. M. and DiCarlo, L.},
  title = {Fast, high-fidelity conditional-phase gate exploiting leakage interference in weakly anharmonic superconducting qubits},
  journal = {Phys. Rev. Lett.},
  volume = {123},
  pages = {120502},
  year = {2019},
  doi = {10.1103/PhysRevLett.123.120502},
}

@article{krinner2019,
  author = {Krinner, S. and Storz, S. and Kurpiers, P. and Magnard, P. and Heinsoo, J. and Keller, R. and L{\"u}tolf, J. and Eichler, C. and Wallraff, A.},
  title = {Engineering cryogenic setups for 100-qubit scale superconducting circuit systems},
  journal = {EPJ Quantum Technol.},
  volume = {6},
  pages = {2},
  year = {2019},
  doi = {10.1140/epjqt/s40507-019-0072-0},
}

@article{gely2020,
  author = {Gely, M. F. and Steele, G. A.},
  title = {{QuCAT}: quantum circuit analyzer tool in {Python}},
  journal = {New J. Phys.},
  volume = {22},
  pages = {013025},
  year = {2020},
  doi = {10.1088/1367-2630/ab60f6},
}

@article{beaudoin2012,
  author = {Beaudoin, F. and da Silva, M. P. and Dutton, Z. and Blais, A.},
  title = {First-order sidebands in circuit {QED} using qubit frequency modulation},
  journal = {Phys. Rev. A},
  volume = {86},
  pages = {022305},
  year = {2012},
  doi = {10.1103/PhysRevA.86.022305}
}

@article{zhang2021,
  author = {Zhang, H. and Chakram, S. and Roy, T. and Earnest, N. and Lu, Y. and Huang, Z. and Weiss, D. K. and Koch, J. and Schuster, D. I.},
  title = {Universal fast-flux control of a coherent, low-frequency qubit},
  journal = {Phys. Rev. X},
  volume = {11},
  pages = {011010},
  year = {2021},
  doi = {10.1103/PhysRevX.11.011010}
}

@article{weiss2022,
  author = {Weiss, D. K. and Zhang, H. and Ding, C. and Ma, Y. and Schuster, D. I. and Koch, J.},
  title = {Fast high-fidelity gates for galvanically-coupled fluxonium qubits using strong flux modulation},
  journal = {PRX Quantum},
  volume = {3},
  pages = {040336},
  year = {2022},
  doi = {10.1103/PRXQuantum.3.040336}
}

@article{schirk2025,
  author = {Schirk, J. and Wallner, F. and Huang, L. and Tsitsilin, I. and Bruckmoser, N. and Koch, L. and Bunch, D. and Glaser, N. J. and Huber, G. B. P. and Knudsen, M. and Krylov, G. and Marx, A. and Pfeiffer, F. and Richard, L. and Roy, F. A. and Romeiro, J. H. and Singh, M. and Södergren, L. and Dionis, E. and Sugny, D. and Werninghaus, M. and Liegener, K. and Schneider, C. M. F. and Filipp, S.},
  title = {Subharmonic control of a fluxonium qubit via a {Purcell}-protected flux line},
  journal = {PRX Quantum},
  volume = {6},
  pages = {030315},
  year = {2025},
  doi = {10.1103/yx15-jyl7}
}

\end{document}